\documentclass{ieeeaccess}
\usepackage{cite}
\usepackage{amsmath,amssymb,amsfonts}
\usepackage{algorithmic}
\usepackage{graphicx}
\usepackage{textcomp}

\usepackage{bm}
\makeatletter
\AtBeginDocument{\DeclareMathVersion{bold}
\SetSymbolFont{operators}{bold}{T1}{times}{b}{n}
\SetSymbolFont{NewLetters}{bold}{T1}{times}{b}{it}
\SetMathAlphabet{\mathrm}{bold}{T1}{times}{b}{n}
\SetMathAlphabet{\mathit}{bold}{T1}{times}{b}{it}
\SetMathAlphabet{\mathbf}{bold}{T1}{times}{b}{n}
\SetMathAlphabet{\mathtt}{bold}{OT1}{pcr}{b}{n}
\SetSymbolFont{symbols}{bold}{OMS}{cmsy}{b}{n}
\renewcommand\boldmath{\@nomath\boldmath\mathversion{bold}}}
\makeatother

\def\BibTeX{{\rm B\kern-.05em{\sc i\kern-.025em b}\kern-.08em
    T\kern-.1667em\lower.7ex\hbox{E}\kern-.125emX}}

\usepackage{url}
\usepackage{threeparttable}

\makeatletter
\let\MYcaption\@makecaption
\makeatother

\usepackage[font=footnotesize]{subcaption}

\makeatletter
\let\@makecaption\MYcaption
\makeatother

\usepackage{subcaption}

\begin{document}
\history{Date of publication xxxx 00, 0000, date of current version xxxx 00, 0000.}
\doi{10.1109/ACCESS.2024.0429000}

\title{SemantiPack:\\An Efficient Real-World Data Compressor\\using Structural and Semantic Metadata}
\author{
  \uppercase{Yoshiteru Nagata}\authorrefmark{1,2},
  \uppercase{Daiki Kohama}\authorrefmark{1},
  \uppercase{Yoshiki Watanabe}\authorrefmark{1},
  \uppercase{Shin Katayama}\authorrefmark{1}, \\
  \uppercase{Kenta Urano}\authorrefmark{1}, \IEEEmembership{Member, IEEE},
  \uppercase{Takuro Yonezawa}\authorrefmark{1}, \IEEEmembership{Member, IEEE}, and \\
  \uppercase{Nobuo Kawaguchi}\authorrefmark{1,3}, \IEEEmembership{Member, IEEE}
}

\address[1]{Graduate School of Engineering, Nagoya University, Nagoya, Aichi Japan (e-mail: teru@ucl.nuee.nagoya-u.ac.jp)}
\address[2]{ExData, Inc., Nagoya, Aichi, Japan (e-mail: contact@exdata.co.jp)}
\address[3]{Institute of Innovation for Future Society, Nagoya University, Nagoya, Aichi Japan}
\tfootnote{This research is partially supported by commissioned research (No.22609) by National Institute of Information and Communications Technology (NICT) and JSPS KAKENHI (No.22H03696, 22K18422, and 22H03580) in Japan.}

\markboth
{Y.Nagata \headeretal: SemantiPack: An Efficient Real-World Data Compressor using Structural and Semantic Metadata}
{Y.Nagata \headeretal: SemantiPack: An Efficient Real-World Data Compressor using Structural and Semantic Metadata}

\corresp{Corresponding author: Yoshiteru Nagata (e-mail: teru@ucl.nuee.nagoya-u.ac.jp).}

\begin{abstract}
The exponential growth of Real-World Data (RWD), primarily collected from IoT sensors and spanning domains such as mobility, environment, and energy consumption, presents critical challenges due to its scale, heterogeneity, and structural variability. Traditional compression methods often fail to adapt efficiently to these complexities, leading to sub-optimal storage and analysis performance. Additionally, while several metadata schemas exist to enhance the availability of RWD, smaller organizations often lack the resources to create and manage metadata effectively. This paper introduces \emph{RWD Profile,} an automatically generatable metadata schema for RWD, and \emph{SemantiPack,} which applies tailored compression to data fields in the individual RWD based on RWD Profile. RWD Profile has two kinds of metadata, Structural Profile and Semantic Profile. Structural Profile is generated through rule-based systems, while Semantic Profile is generated using large language models (LLMs) to capture semantic data properties. On the other hand, SemantiPack performs compression at the data field level in RWD using RWD Profile to achieve higher compression ratios. Experimental results demonstrate up to 23.2\% improved compression rate for JSON and 19.3\% for CSV compared to conventional methods while maintaining a faster or equivalent processing speed compared to conventional methods. Furthermore, SemantiPack supports lossy compression for applications prioritizing storage over precision. This research not only improves compression efficiency but also establishes a scalable solution for automated analysis and sustainable data utilization, paving the way for advancements in RWD management.
\end{abstract}


\titlepgskip=-21pt

\maketitle

\section{Introduction}
\label{sec:introduction}

\PARstart{R}{eal-world} Data (RWD) refers to time-series records of various phenomena occurring in the real world, such as human mobility, logistics, meteorology, electricity usage, and the like. Many industries actively collect RWD to obtain value for applications such as marketing, congestion mitigation, crime prevention, and power distribution optimization. However, as the volume of collected RWD grows, the costs associated with storing and analyzing RWD escalate significantly. As a result, organizations often leave RWD unused or delete it without obtaining its potential value. Therefore, there is a growing demand for mechanisms that can efficiently reduce RWD size while preserving its value.

\begin{figure*}[t]
  \centering
  \includegraphics[width=\linewidth]{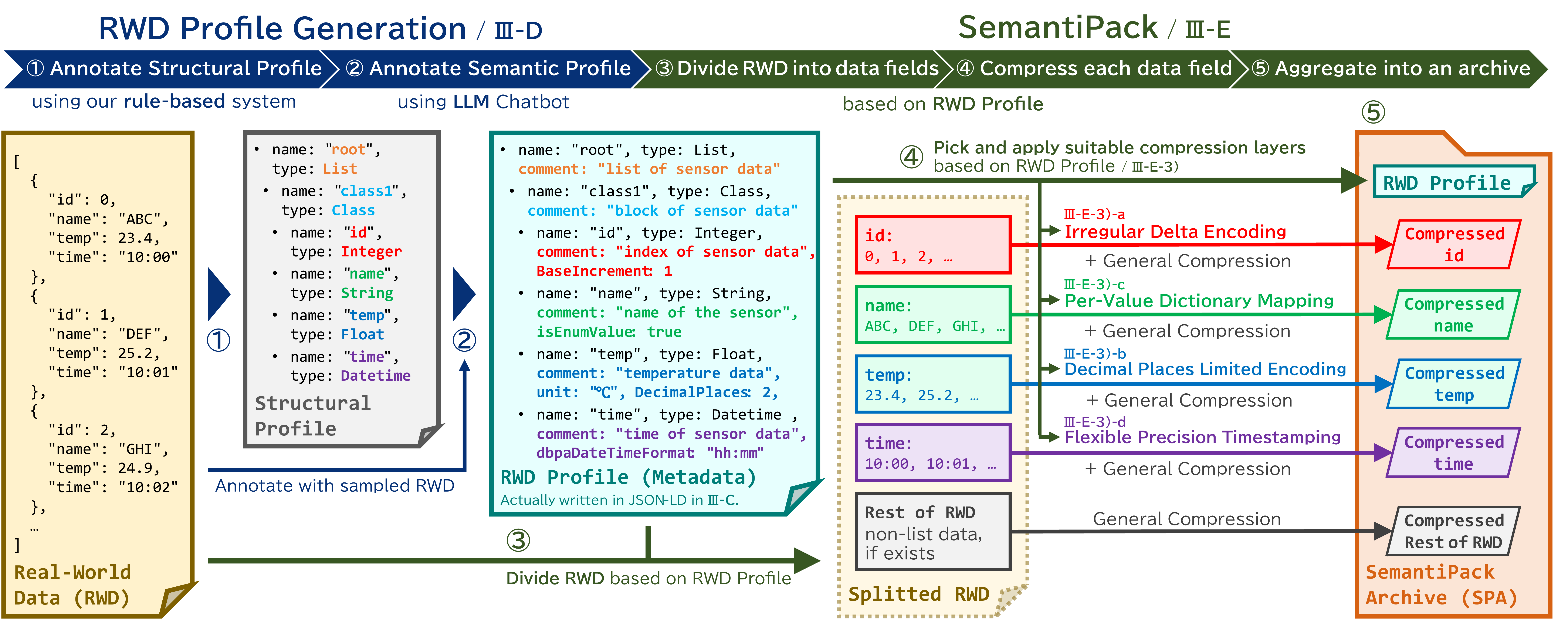}
  \caption{\textbf{Overview of Proposed Method: SemantiPack with RWD Profile.}}
  \label{fig:3-1}
\end{figure*}

To solve this issue, prior work has largely followed two complementary tracks: (i) \emph{Semantic Web approaches} that attach rich, machine-readable metadata to RWD, and (ii) \emph{Data compression techniques} that shrink the storage footprint of such data without losing its analytical value. 
In the Semantic Web domain, there are some efforts including Resource Description Framework (RDF) \cite{w3c_rdf} and Linked Open Data (LOD) \cite{lod}. RDF, a metadata description framework by W3C, features schemas like schema.org \cite{schema_org}, which standardizes metadata descriptions for web resources, and RDF Cube \cite{w3c_cube}, designed to annotate tabular data. Other approaches include SensorML \cite{sensor_ml} and swecommon \cite{swe_common}, which describe metadata for spatio-temporal data sensing, and ontology-driven research for annotating spatio-temporal media \cite{fi15070225}.

In the Data compression domain, many techniques have been studied for diverse applications, exhibiting various characteristics in terms of compression ratio, speed, and usability.
General-purpose lossless compression techniques, such as Deflate \cite{DEFLATE-1.3} and LZMA \cite{lzma_sdk} offer moderate compression ratios for any data.
Content-specific methods, including JPEG \cite{jpeg_w3c}, MP3 \cite{mp3_iso}, and H.264 \cite{h264_itu}, offer high compression ratios using characteristics of human perception.
Serialization techniques, such as Google Protocol Buffers \cite{protobuf} and Microsoft Bond \cite{ms-bond}, offer fast compression and decompression speeds to improve communication efficiency.
Large-scale numerical data compression techniques, including Discrete Cosine Transform (DCT), Discrete Wavelet Transform (DWT), and predictive coding, are being used to improve the efficiency of RWD storage and retrieval.
Columnar compression methods, such as Apache Cassandra \cite{Apache-Cassandra}, and Apache Parquet \cite{Apache-Parquet}, can compress large-scale tabular data efficiently.

Despite these advancements, challenges persist. In the Semantic Web domain, metadata schemas and descriptions for RWD, particularly raw RWD from IoT sensors, vary significantly depending on devices and software, hindering standardization \cite{w3c_wot_open_day_2018}. Also, to facilitate data compression and visualization, metadata that encapsulates both general and detailed semantic characteristics is desirable. Furthermore, assigning metadata to the numerous forms of RWD is labor-intensive, as most organizations rely heavily on manual curation \cite{clir_org_pubs_reports_pub152_linked-data-survey_part03_why}. In university research labs and small to medium-sized enterprises, there is often a shortage of personnel to create and maintain metadata for RWDs. As a result, when personnel changes occur within the organization, the knowledge required to handle the RWD may be lost, rendering the collected RWD unusable and wasting its potential value \cite{weforum_how_can_smes}.

There are also some limitations to compressing RWDs efficiently. 
When compressing RWD, practitioners typically rely on two contrasting strategies. (i) If the dataset is already well-organized in a clean tabular form, columnar database systems, such as Google BigQuery \cite{Google-BigQuery}, and Amazon Redshift \cite{Amazon-Redshift}, are commonly employed; however, they demand costly storage resources and cannot process non-tabular formats such as JSON efficiently. (ii) Conversely, when the data are not neatly structured as tables, general-purpose methods are often used, yet these approaches disregard the data’s internal structure, resulting in inferior compression ratios and slower processing speeds.
While many compression approaches have been explored in the fields of Wireless Sensor Networks (WSNs) \cite{9551970,NASSRA2023100806,https://doi.org/10.1155/2012/539638,8130816,KETSHABETSWE2024e02008,9445966} and High-Performance Computing (HPC) \cite{4148768,7516069,6876024}, these methods are specialized for specific types of data sequences and do not apply to a broad range of datasets.

To address these issues, we have been studying the sustainable Real-World Data Brewing Platform (DBP) \cite{10.1145/3643832.3661423}. In this paper, we propose the metadata schema, termed \emph{RWD Profile,} which can automatically be generated and useful for data compression and analysis.
We also propose a new data compression method called \emph{SemantiPack} which utilizes RWD Profile for efficiently compressing RWDs. In this paper, we first generate RWD Profile for the target RWD and then apply SemantiPack guided by the profile, as shown in Fig.~\ref{fig:3-1}.

RWD Profile describes the structure and semantic metadata of RWD files. Our implementation extends schema.org's Dataset metadata to raw data collected from real-world sources, aiming to simplify and automate data analysis. To mitigate the burden of creating structural metadata, we also propose and evaluate an automatic metadata generation method leveraging generative AI technologies.

SemantiPack introduces an intermediate compression layer based on RWD Profile. This framework achieves higher compression ratios while maintaining processing speed by applying suitable compression layers to individual data fields based on their structural and semantic features, including types, sequences, and patterns, in parallel. This method is also designed to support not only tabular data but also more complicated data written in JSON. It also incorporates lossy compression techniques to further reduce data size for fields where granularity or precision can be compromised. 

Experimental results show that the proposed method achieves up to 23.2\% higher compression ratios for JSON data and 19.3\% for CSV data than widely used baselines while preserving equal or faster processing throughput.
Furthermore, by enriching RWD Profile with data-type–specific metadata and integrating compression techniques drawn from prior work, the SemantiPack can be generalized beyond CSV and JSON to a wider range of structured formats and is expected to yield an even better compression ratio.

Our contributions are summarized as follows:
\begin{itemize}
    \item Definition of the metadata schema for Real-World Data (RWD), called \textit{RWD Profile}, to enable the sustainable utilization of RWD.
    \item Design and empirical validation of \textit{SemantiPack}, a field-level data compression method guided by RWD Profile that compresses CSV, JSON, and nested list structures, that achieves higher compression ratios while retaining processing speeds comparable to conventional methods.
    \item Development and evaluation of a system combining rule-based and LLM-assisted methods for the automatic generation of RWD Profile.
\end{itemize}

\section{Related Work}

There are three main research areas for metadata enrichment and compression of Real-World Data (RWD):
\textbf{(i) Metadata models:} The Semantic Sensor Web~\cite{4557983}, the SSN ontology~\cite{10.3233/SW-180320}, and SensorML~\cite{sensor_ml} improve machine-understandability of RWDs.
\textbf{(ii) Automated metadata generation:} From early XML-based generators~\cite{5663837} to recent LLM-assisted pipelines~\cite{singh2025leveragingretrievalaugmentedgenerative}, researchers strive to reduce the manual generation cost of rich metadata.
\textbf{(iii) Compression of structured data:} Column-oriented formats such as Apache Parquet~\cite{Apache-Parquet}, adaptive encoders like BtrBlocks~\cite{10.1145/3589263}, and numerical compressors for HPC~\cite{7516069} deliver impressive ratios but assume flat, well-typed tables.

Yet none of these strands jointly addresses \emph{deeply nested, heterogeneous RWD} while preserving useful metadata during long-term archival.
This section reviews prior studies related to the proposed methods for metadata models, annotation, and data compression of RWD and discusses their challenges.

\begin{table*}[htbp]
  \centering
  \caption{\textbf{Comparison of existing data compression methods and our proposed method.}}
  \label{fig2-1}
  \includegraphics[width=\linewidth]{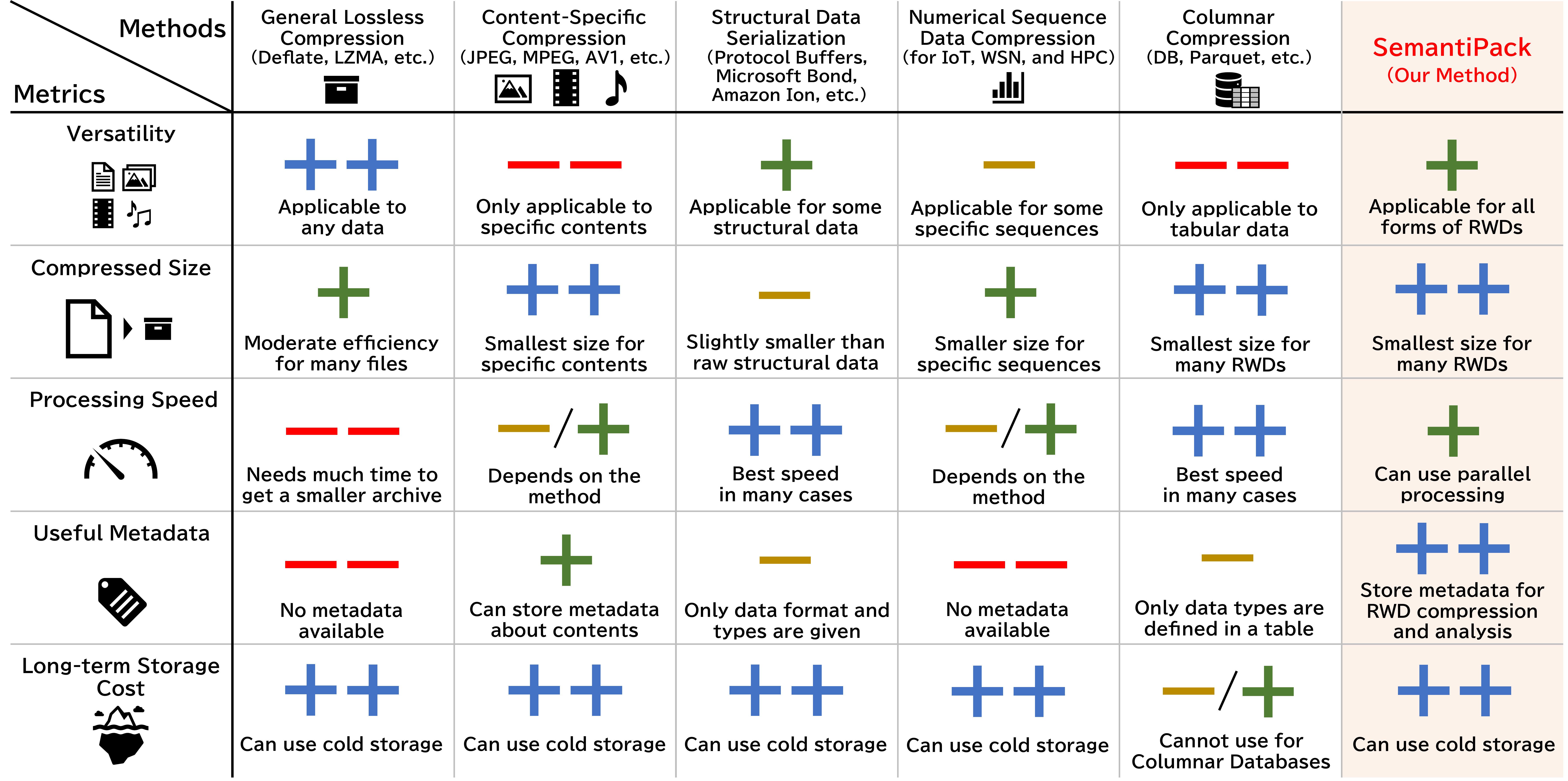}
\end{table*}

\subsection{Metadata Models and Generation for RWD}
The Semantic Sensor Web, proposed by A. Sheth et al. \cite{4557983}, enhances the interoperability of sensor data by adding semantic information, enabling support for more complex queries. P. Barnaghi \cite{10.4018/jswis.2012010101} highlighted the importance of semantic technologies for interoperability and knowledge extraction on the Internet of Things (IoT).

In the Semantic Web domain, there are some ontologies and frameworks, including RDF \cite{w3c_rdf} and JSON-LD, which have advanced the description of relationships among data.
CUBE \cite{w3c_cube} provides a model for describing statistical data structures.
SensorML \cite{sensor_ml} and swecommon \cite{swe_common} describe metadata for sensing devices, including sensing specifications, locations, and output formats.
Using these techniques, DBpedia converts information from Wikipedia into LOD format.
Also, government and municipal statistical datasets are increasingly organized using LOD frameworks in Japan \cite{japan_lod}.

Many research efforts aim to annotate growing RWDs with ontology-based semantic metadata \cite{ontology_metadata}.
A. Haller et al. \cite{10.3233/SW-180320} introduced the Semantic Sensor Network (SSN) ontology for describing sensors, actuators, samplers, and their activities. This ontology supports a wide range of applications, including satellite imagery, scientific monitoring, and the like.
Kawashima et al. \cite{10.1145/1315903.1315907} explored the metadata management system for SSNs.
J. Mize \cite{5663837} proposed a method for generating diverse metadata directly from datasets using XML.

However, some challenges have not been solved.
First, CUBE is primarily suited for statistical data in tabular formats and lacks the flexibility to describe the diverse structures of RWD, such as those collected from IoT sensors.
Second, SensorML provides well-defined schemas for sensing data but lacks metadata for characteristics like data continuity and numerical ranges, which are crucial for advanced data compression.
Finally, the automated generation of metadata tailored for RWD compression and LLM-based generation methods remains unexplored.

\subsection{Compression Techniques for Structured Data}
Data compression techniques have been extensively studied across various domains and can be broadly categorized into five types in the context of RWD compression:

\textbf{General Lossless Compression}: Various general lossless data compression methods have been studied, starting with LZ77/LZ78 \cite{1055714,1055934} by A. Lempel and J. Ziv et al., LZMA/LZMA2 \cite{lzma_sdk}, Bzip3 \cite{BZip3}, and Zstandard \cite{Zstandard} achieve high compression ratios. Deflate \cite{DEFLATE-1.3}, known for its speed, is frequently used for communication. These methods are mostly improvements on Lempel-Ziv (LZ) compression methods. Therefore, they compress byte sequences without considering the inherent structure and contents of the data.

\textbf{Content-specific Compression}: Content-specific compression techniques, designed for images, audio, and video, demonstrate high performance for their respective domains:
\begin{itemize}
    \item Images: PNG \cite{rfc2083}, JPEG \cite{jpeg_w3c}, etc.
    \item Audio: FLAC \cite{flac_xiph}, MP3 \cite{mp3_iso}, etc.
    \item Video: h264 \cite{h264_itu}, AV1 \cite{av1_aomedia}, etc.
\end{itemize}
These techniques leverage data structure and human perceptual characteristics. However, no specialized compression method exists for RWD as a unique content type.

\textbf{Structural Data Serialization}: Serialization methods rewrite structured data into alternative formats, including Google Protocol Buffers \cite{protobuf}, Microsoft Bond \cite{ms-bond}, Amazon Ion \cite{amazon-ion}, and JSON BinPack \cite{viotti2022benchmarkingjsonbinpack}.
While primarily used for efficient communication, these methods achieve a moderate compression ratio in general.

\textbf{Numerical Sequence Data Compression}: Numerical data compression methods include both lossless and lossy approaches, including discrete cosine transform (DCT), discrete wavelet transform (DWT), quantization, predictive coding, and function approximation.
Recent research focuses on optimizing these techniques for the collection and storage of RWD, particularly in the fields of wireless sensor networks (WSNs) \cite{9551970,NASSRA2023100806,https://doi.org/10.1155/2012/539638,8130816,KETSHABETSWE2024e02008,9445966} and High-Performance Computing (HPC) \cite{4148768,7516069,6876024}. D. Zheng et al. \cite{9445966} proposed a dynamic data compression method for WSNs based on grid deduplication. The method uses grid-based sensor node spatial positioning and big data fusion to realize dynamic feature mining of WSN data. Then, it achieves data compression and adaptive detection of the WSN. P. Lindstrom et al. \cite{6876024} introduced a fixed-rate, near-lossless compression scheme for floating-point data, enabling random access at block granularity for HPC. However, these algorithms and methods are optimized for specific types of data and particular use cases, making them unsuitable for the various types of RWDs.

\textbf{Columnar Compression Techniques}: 
Beyond column-oriented DB engines such as Apache Cassandra \cite{Apache-Cassandra}, Google BigQuery \cite{Google-BigQuery}, and Amazon Redshift \cite{Amazon-Redshift}, columnar \emph{file} formats and research prototypes also exploit column-wise locality to achieve high compression ratios. 
\emph{Apache Parquet} \cite{Apache-Parquet} organizes the values of each attribute into contiguous pages and applies per-page encodings such as dictionary encoding, run-length encoding, delta encoding, and the like. 
\emph{BtrBlocks}\cite{10.1145/3589263} extends this idea for cloud data lakes: at load time it selects the cheapest of several lightweight encoders for every 65 KB block, yielding up to 3× faster scans than gzip-compressed Parquet at comparable size. 
\emph{White-box Compression}\cite{Ghita2020WhiteboxCL} goes a step further by learning functional dependencies among columns; only a minimal set of physical attributes is stored together with a header that shows how to derive the remaining logical columns at query time, enabling predicate push-down directly on the compressed representation. 
Across these systems, three properties recur:  
(i) \emph{column locality}, which maximizes value homogeneity and thus compressibility;  
(ii) \emph{adaptive, per-column encoding} (dictionary, RLE, delta, etc.) chosen according to data statistics; and  
(iii) \emph{late materialization with predicate push-down}, therefore only the columns (and even blocks) required by a query are decompressed.  
While these features deliver excellent space savings and I/O reduction, most techniques assume relatively flat, well-typed tables, and ingesting nested data structure (in JSON or XML) remains costly; our approach targets this gap.

\subsection{Remaining Problems and Our Approach}

A comprehensive comparison of these existing data compression methods and our proposed method is shown in Table.~\ref{fig2-1}. For the long-term storage of RWDs, current practices often involve (i) storing tabular data into columnar databases and applying columnar compression or (ii) exporting data into CSV/JSON files and compressing them using general-purpose techniques. However, these approaches can result in inefficiencies, such as higher storage costs or larger file sizes. On the other hand, the diversity in the structure and granularity of RWD complicates the application of more efficient compression techniques optimized for specific data types or structures.
Additionally, when RWDs are stored within an organization for a long period, knowledge of how to handle the RWDs may be lost, even if the data itself remains. As a result, organizations often leave RWD unused or delete it without harnessing its potential value.

To address these issues, this study proposes a metadata-based, field-level compression method (\textit{SemantiPack} with \textit{RWD Profile}) as an optimal approach for the long-term storage of RWDs. SemantiPack enables storage-efficient, high-speed compression while keeping support to CSV/JSON data with nested-list structures by utilizing structural and semantic metadata within RWD Profile. We have been continuously exploring the specifications of RWD Profile as part of our research on the sustainable real-world Data Brewing Platform (DBP) \cite{10.1145/3643832.3661423}. In this paper, we define the metadata necessary for SemantiPack within the RWD Profile, propose and evaluate the automatic generation of RWD Profiles, and further introduce and validate SemantiPack for various types of RWDs.

\section{Proposed Method}\label{sec:proposed_method}

To achieve sustainable Real-World Data (RWD) utilization, we propose a metadata schema called \textit{RWD Profile} and a metadata-driven compression method called \textit{SemantiPack}.
In addition, to automatically perform SemantiPack from RWD, we also propose a method for automatically generating the RWD Profile.

The RWD Profile is a metadata that represents the data structure and various characteristics of Real-World Datasets (RWDs). The RWD Profile extends the conventional metadata definitions for RWDs, such as schema.org \cite{schema_org} and SensorML \cite{sensor_ml}. It includes basic structural metadata (e.g., names, precision, numerical ranges, units, and data types) as well as more detailed semantic metadata (e.g., semantic data types, scales, datetime formats, and descriptions). The RWD Profile can be utilized for tasks such as data compression, visualization, and analysis. While we implemented the RWD Profile schema as an extension of schema.org's "Dataset" class, it can also be adapted as an extension of other metadata description methods, such as SensorML's SWE \cite{swe_common}.

We also propose an efficient metadata-based data compression method, \textit{SemantiPack}. In SemantiPack, RWD is divided based on the data fields indicated in the RWD Profile, and an appropriate compression method is applied to each data field like Apache Parquet \cite{Apache-Parquet}. Furthermore, we support \emph{semantic metadata-based compression}, \emph{efficient sub-list compression}, and \emph{structure-oriented parallel processing} in SemantiPack to improve compression ratio while keeping equivalent compression and decompression speeds compared to conventional methods.

Finally, to automate the generation of RWD Profiles, we developed an automated RWD Profile generation engine. This engine generates structural and semantic metadata in the RWD Profile automatically. The structural metadata was generated using structure recognition engines we developed, tailored for each file format such as CSV and JSON. The semantic metadata was generated using an LLM.

In the subsequent sections, we describe the JSON-LD schema of the RWD Profile, its automated generation method, and the SemantiPack method for various RWDs.

\subsection{Overview of the Proposed Method}

The proposed method involves two major steps, RWD Profile Generation and SemantiPack, as shown in Fig.~\ref{fig:3-1}.
In RWD Profile Generation, RWD Profile is generated using our engine and an LLM. Details of the JSON-LD format used for the RWD Profile are shown in \ref{sec:propose-spec-rwdp}. The RWD Profile generation procedure and an example are shown in \ref{sec:propose-gen-rwdp} and Appendix~\ref{appendix-rwd-example}, respectively.

In SemantiPack, the RWD is divided into individual data fields (columns in CSV or keys in JSON), and compression is applied to each data field in parallel to create a highly efficient compressed archive, called SemantiPack Archive (SPA). The detailed compression and decompression process of SemantiPack is described in \ref{sec:propose-dbpa}.

\subsection{Target RWD in this study}\label{sec:example-rwd}

In this study, we primarily focus on the following two types of RWD in CSV/JSON format.

\subsubsection{Example 1: CSV File}

The following illustrates an example of RWD in CSV format that contains columns for \texttt{datetime}, \texttt{id},  \texttt{seq}, \texttt{latitude}, and \texttt{longitude} values in sequence:

\begin{tiny}\begin{verbatim}
2023-01-01T00:00:00,6909fcbb-ef24-4f9b-8981-4a81297cb133,100,35.987903,136.88374
2023-01-01T00:01:02,ba3364b5-662e-4909-b6d1-0e59d8b34beb,101,35.987008,136.88371
2023-01-01T00:01:58,72b81471-ed17-4f2d-8df7-1249f7daf08f,102,35.988905,136.83374
2023-01-01T00:03:00,2159cb54-b22d-4fa8-8a12-7eeeb41f4348,103,35.967909,136.88344
2023-01-01T00:04:01,98f1b873-31fc-4d6c-a3c6-3ca562830c14,104,35.917918,136.85375
...
\end{verbatim}\end{tiny}

The corresponding RWD Profile represented in JSON-LD format is shown in Appendix~\ref{appendix-rwd-example-1}.

\subsubsection{Example 2: JSON File}

The following JSON file is another example of RWD including an array of objects, each representing a record with fields such as \texttt{dateStart}, \texttt{dateEnd}, \texttt{id}, and \texttt{positions}:

\begin{tiny}\begin{verbatim}
[
  {
    "dateStart": "2023-01-01T00:00:00",
    "dateEnd": "2023-01-01T01:59:59",
    "id": "6909fcbb-ef24-4f9b-8981-4a81297cb133",
    "deviceType": "ABC",
    "points": [
        { "latitude": 35.9879087, "longitude": 136.883749 },
        { "latitude": 35.9879086, "longitude": 136.883751 },
        ...
    ]
  },
  {
    "dateStart": "2023-01-01T00:01:02",
    "dateEnd": "2023-01-01T02:01:01",
    "id": "ba3364b5-662e-4909-b6d1-0e59d8b34beb",
    "deviceType": "DEF",
    "points": [
        { "latitude": 35.9879035, "longitude": 136.883732 },
        { "latitude": 35.9879037, "longitude": 136.883730 },
        ...
    ]
  },
  ...
]
\end{verbatim}\end{tiny}

The corresponding RWD Profile represented in JSON-LD format is shown in Appendix~\ref{appendix-rwd-example-2}.

Note that SemantiPack is most effective when the RWD contains many repeated occurrences of the same type, value, or class (roughly 100 + repetitions).
Because SemantiPack uses dedicated layers that compact those repetitions and embeds an RWD Profile in every archive, an RWD with only a small number of such repetitions may see the profile’s size overhead outweigh any savings, producing a larger archive than conventional methods.

\subsection{Specification of RWD Profile}\label{sec:propose-spec-rwdp}

\subsubsection{JSON-LD Schema of RWD Profile}

As part of our proposed method, we developed a JSON-LD schema for the RWD Profile, which is publicly available on GitHub \cite{exdata-inc/dbp-schema}.
The schema extends schema.org's data structure description and the representations within the \texttt{@graph} element under JSON-LD standards.

\subsubsection{Schema Description}

The schema defines the \texttt{RealWorldDataFieldProfile} class, which represents the RWD Profile of each RWD:
\begin{itemize}
    \item The property \texttt{dbp:structure} includes the class \texttt{dbp:RealWorldDataStructureGraph}, which describes the data structure of RWD.
    \item Other properties provide detailed format information about JSON or CSV files. For example, the newline characters within a file or the string used for indentation in a JSON file.
\end{itemize}

The \texttt{dbp:RealWorldDataStructureGraph} class describes data structures in compliance with JSON-LD.
The \texttt{@graph} property of \texttt{dbp:RealWorldData} \texttt{StructureGraph} contains a list of classes (objects) representing the data structure of RWD.
Each class object within the \texttt{@graph} has the properties shown in Table~\ref{table:1} in Appendix~\ref{appendix-rwd}.

There are also some additional properties in the \texttt{RealWorldDataFieldProfile} class to support metadata describing RWD file representation formats, such as character encoding, the presence or absence of CSV headers, field delimiters, and whether or not JSON is indented and which indentation characters are used. These metadata are stored in the RWD Profile under property names like \texttt{schema:encodingFormat} and \texttt{dbp:csvHasHeader}, as shown in Appendix \ref{appendix-rwd-example}. SemantiPack leverages these properties to faithfully reproduce the original data format upon decompression, achieving high compatibility with a wide range of data collection, storage, and analysis tools.

\subsection{RWD Profile Generation Method}\label{sec:propose-gen-rwdp}

To generate the RWD Profile, we developed a structured profile assignment system that recognizes and extracts the data structures of RWDs, as shown in the left side of Fig.~\ref{fig:3-1}. The metadata categorized as \textit{Structural} in Table~\ref{table:1} in Appendix~\ref{appendix-rwd} is automatically generated by this system. Subsequently, the generated Structural Profile, along with a subset of sampled RWD, is input into a large language model (LLM) using predefined prompts in Appendix~\ref{appendix-prompt-examples}. This process generates semantic metadata (e.g., semantic data types, scales, datetime formats, and human-readable descriptions), referred to as the \textit{Semantic Profile}, which is otherwise challenging to assign mechanically. Finally, the Structural Profile and the Semantic Profile are merged to produce the RWD Profile as the metadata for RWDs.

\subsection{SemantiPack Process}\label{sec:propose-dbpa}

This section explains the process of data compression and decompression in SemantiPack, as illustrated on the right side of Fig.~\ref{fig:3-1}.

\subsubsection{Overview of the SemantiPack Compression Process}
The SemantiPack compression process is composed of the following steps:
\begin{enumerate}
    \item Read and parse an RWD and its RWD Profile.
    \item Divide the RWD into data fields based on the RWD Profile (structural decomposition).
    \item Apply compression layers optimized for each divided data field based on the RWD Profile.
    \item Compress each compressed data fields and the remaining parts of the divided data using the \texttt{xz} program.
    \item Combine the compressed files and the RWD Profile into a single archive file for output.
\end{enumerate}

Conventional LZ-based compression methods \cite{lzma_sdk,BZip3,Zstandard,DEFLATE-1.3} can handle arbitrary data precisely because they do not care about data structure. By contrast, SemantiPack and other columnar-based compression \cite{Apache-Parquet,10.1145/3589263,Ghita2020WhiteboxCL} apply structure-aware techniques that choose the most suitable algorithm for each structural component within the data, thereby achieving both higher compression ratios and faster processing times. The detailed compression process is illustrated in Fig.~\ref{fig:3-5}.

\subsubsection{Key features of the SemantiPack}
SemantiPack has three main characteristics that distinguish it from other methods.
First, at step 3) in the previous compression process, SemantiPack uses not only Structural Profile but also Semantic Profile (e.g., semantic data types, datetime formats, and the like) in RWD Profile. This allows it to compress many RWDs in a smaller size than conventional methods. Furthermore, additional detailed metadata for specific data types allows SemantiPack to faithfully reproduce the original RWD.

Second, to accommodate the nested list structures (sub-list), SemantiPack first extracts every sub-list instance that shares the same data field in the RWD.
Then, it concatenates all sub-list instances into a single buffer and compresses it together, as shown in Fig.~\ref{fig:3-13}. At the same time, it emits an index list that records, for each sub-list, the starting ordinal position of its first element in the aggregated buffer; this auxiliary structure allows the original hierarchy to be reconstructed.
Although Apache Parquet relies on the Dremel encoding scheme \cite{10.14778/1920841.1920886}, its use of Repetition Levels and Definition Levels can introduce substantial overhead when a single list contains a very large number of unique entries, which is a typical characteristic of RWDs. 

\begin{figure}[t]
  \begin{center}
      \includegraphics[width=\linewidth]{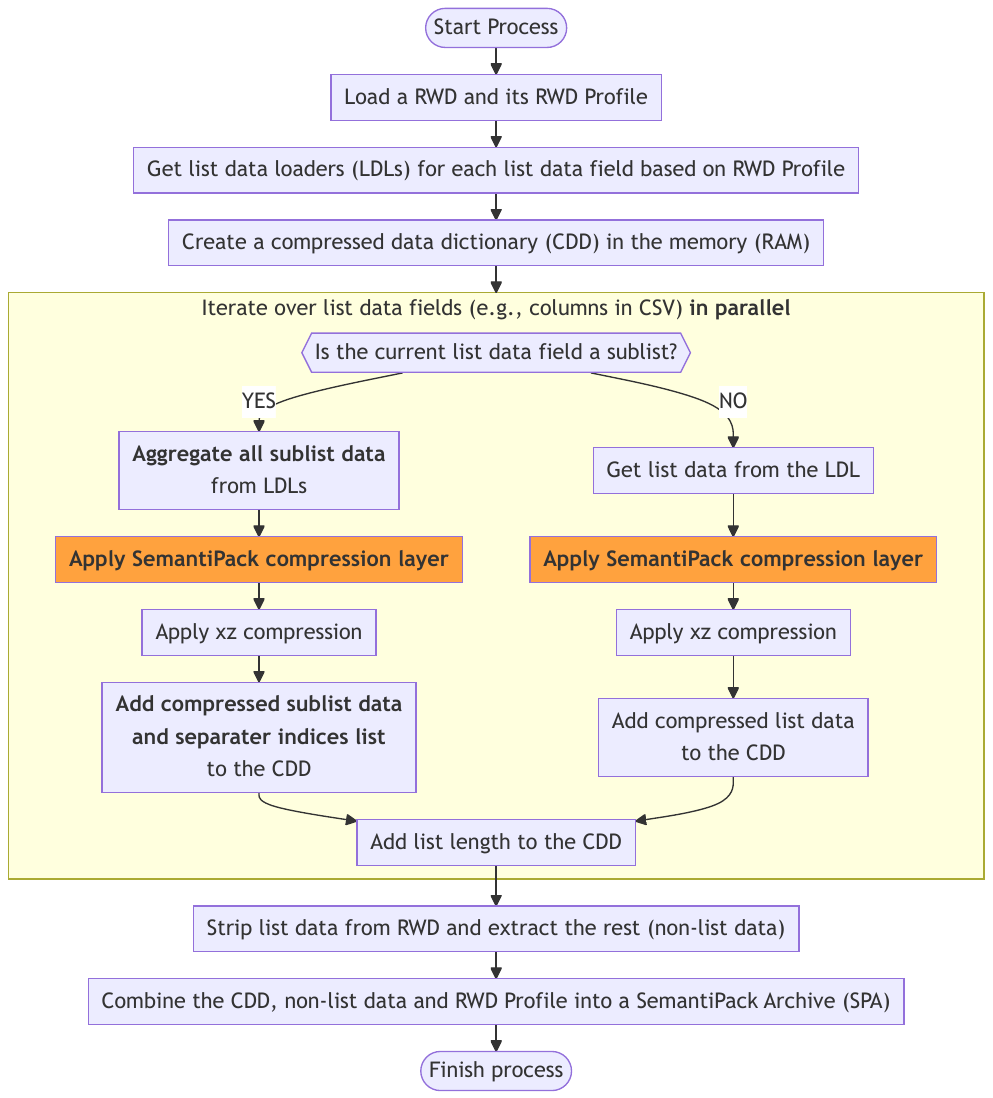}
      \caption{\textbf{Detailed compression process in SemantiPack.}}
      \label{fig:3-5}
  \end{center}
\end{figure}

Finally, to achieve parallel processing in Fig.~\ref{fig:3-5}, SemantiPack prepares a column data loader that retrieves data from each data field at step 2), and uses the column data loader in each thread at steps 3) and 4). As a result, although our compression steps are more complex than those of ordinary file compressors, they still match conventional tools in both compression and decompression speeds.

\begin{figure}[t]
  \begin{center}
      \includegraphics[width=\linewidth]{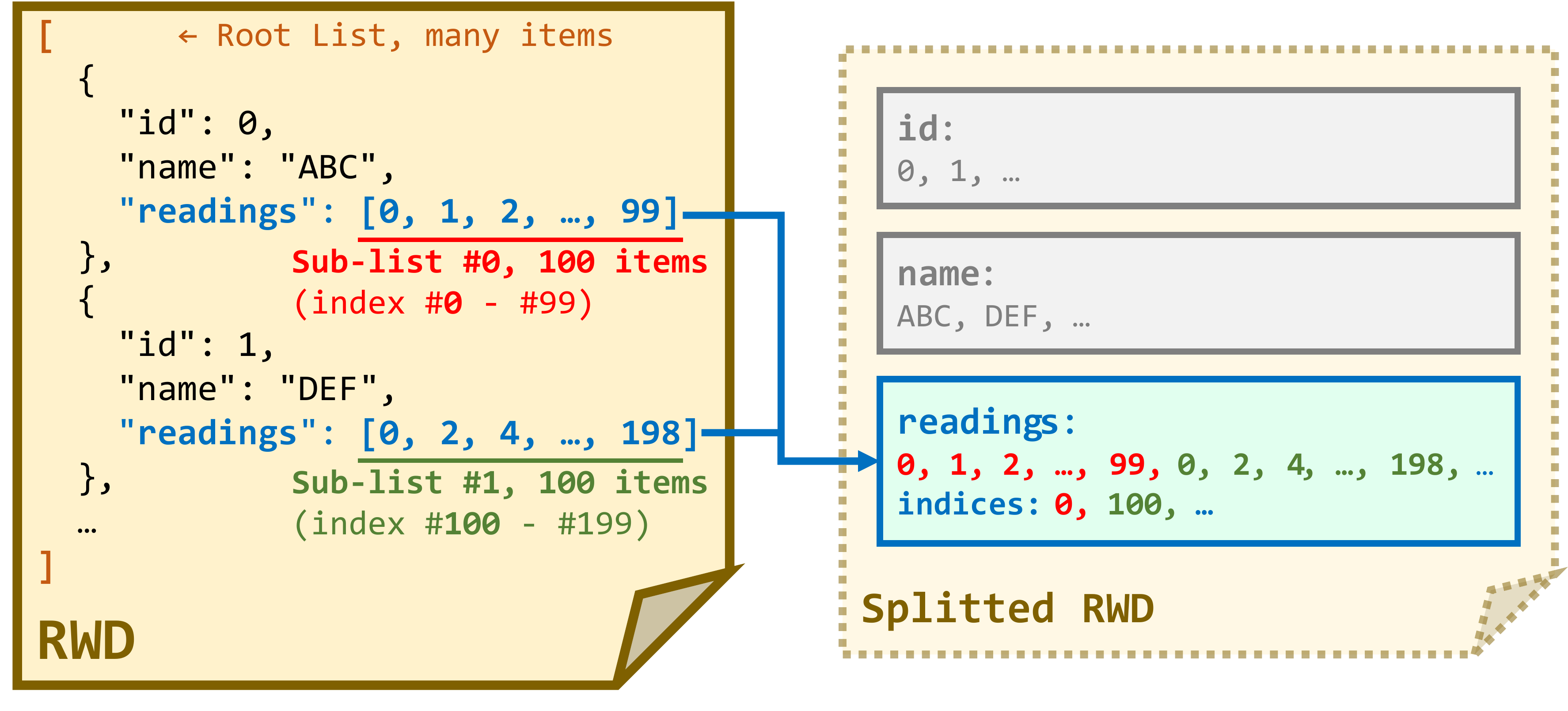}
      \caption{\textbf{Preprocess for compression of nested list structures.}}
      \label{fig:3-13}
  \end{center}
\end{figure}

\subsubsection{Compression Layers Used in This Study}
SemantiPack employs multiple compression layers tailored to the data types and arrangement patterns of the data fields. The framework includes both lossless and lossy compression techniques, as illustrated in Table~\ref{table:lossless_layers} and Table~\ref{table:lossy_layers}, respectively. Some of the compression layers use Semantic Profiles (e.g., semantic data types and datetime formats) to improve compression ratio than other methods.

\begin{table*}[t]
\centering
\caption{\textbf{Applied Compression Layers for Different Data Types and Patterns for Lossless Compression.}}
\label{table:lossless_layers}
\begin{tabular}{l|l|l|l|l|l}
\hline
\textbf{Data Type} & \textbf{Mostly Constant} & \textbf{Sequential (\textgreater75\%)} & \textbf{Sequential (\textless75\%)} & \textbf{Random}               & \textbf{Enumerable}          \\ \hline\hline
Integer & Middle-out Compression & Irregular Delta Encoding & \begin{tabular}{c}Flexible Bytes\\Differential Encoding\end{tabular} & \begin{tabular}{c}Range Limited\\Encoding / None \end{tabular} & \begin{tabular}{c}Range Limited\\Encoding / None \end{tabular} \\ \hline
Float              & \multicolumn{5}{|c}{Decimal Places Limited Encoding / None} \\ \hline
String             & \multicolumn{4}{|c|}{None} & {\tabcolsep = 0pt \begin{tabular}{c}Per-Value Dictionary\\Mapping\end{tabular}}  \\ \hline
Datetime           & \multicolumn{4}{|c|}{Flexible Precision Timestamping / None} & - \\ \hline
\end{tabular}
\end{table*}

\begin{table*}[t]
\centering
\caption{\textbf{Applied Compression Layers for Different Data Types and Patterns for Lossy Compression.}}
\label{table:lossy_layers}
\begin{tabular}{l|l|l|l|l|l}
\hline
\textbf{Data Type} & \textbf{Mostly Constant} & \textbf{Sequential (\textgreater75\%)} & \textbf{Sequential (\textless75\%)} & \textbf{Random}               & \textbf{Enumerable}          \\ \hline\hline
Integer & Middle-out Compression & Irregular Delta Encoding & \begin{tabular}{c}Flexible Bytes\\Differential Encoding\end{tabular} & \begin{tabular}{c}Range Limited\\Encoding / None \end{tabular} & \begin{tabular}{c}Range Limited\\Encoding / None \end{tabular} \\ \hline
Float & Middle-out Compression & \multicolumn{4}{|c}{Range-Precision Limited Encoding / Decimal Places Limited Encoding / None} \\ \hline
String             & \multicolumn{4}{|c|}{None} & {\tabcolsep = 0pt \begin{tabular}{c}Per-Value Dictionary\\Mapping\end{tabular}}  \\ \hline
Datetime           & \multicolumn{4}{|c|}{Flexible Precision Timestamping / None} & - \\ \hline
\end{tabular}
\end{table*}

\paragraph{Compression Layers for Integer Data List}
Integer Data is used in various contexts within RWD, such as representing sensor IDs, measured values, or some form of ordering. These integer data often exhibit specific characteristics in terms of their range or patterns. In this method, compression techniques tailored to these characteristics are applied to optimize the handling of such Integer Data, including Middle-out Compression, Flexible Bytes Differential Encoding, and Range Limited Encoding.

\textbf{Middle-out Compression}:
This technique stores the XOR results between the current and previous values, making it effective for data with mostly constant values. When values remain unchanged, only "zero" is stored, therefore we used this technique for mostly constant values. The approach is inspired by the method used in Facebook Gorilla \cite{10.14778/2824032.2824078}, but it operates at the byte level instead of the bit level.

\begin{figure}[t]
    \centering
    \includegraphics[width=0.6\linewidth]{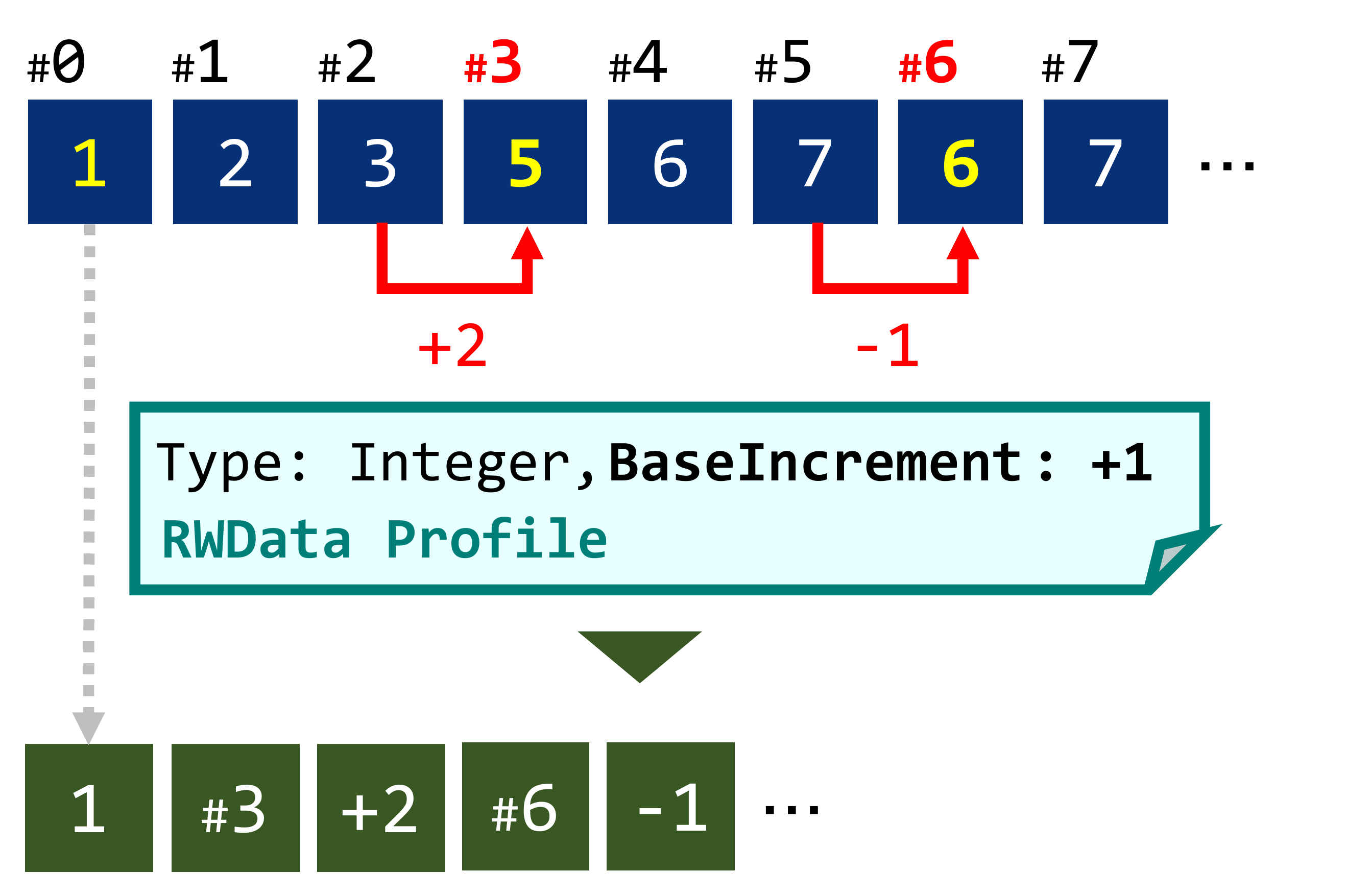}
    \caption{\textbf{Irregular Delta Record for sequential integer values.}}
    \label{fig:irregular_delta}
\end{figure}

\textbf{Irregular Delta Record}:
For properties where at least 75\% of differences between continuous values match a predefined \texttt{BaseIncrement}, this method stores only the indices and differences of outliers, as shown in Fig.~\ref{fig:irregular_delta}.
By only storing them, we can reduce the storage for highly sequential values.
The threshold (75\%) was determined by our preliminary experiment.

\begin{figure}[t]
    \centering
    \includegraphics[width=0.6\linewidth]{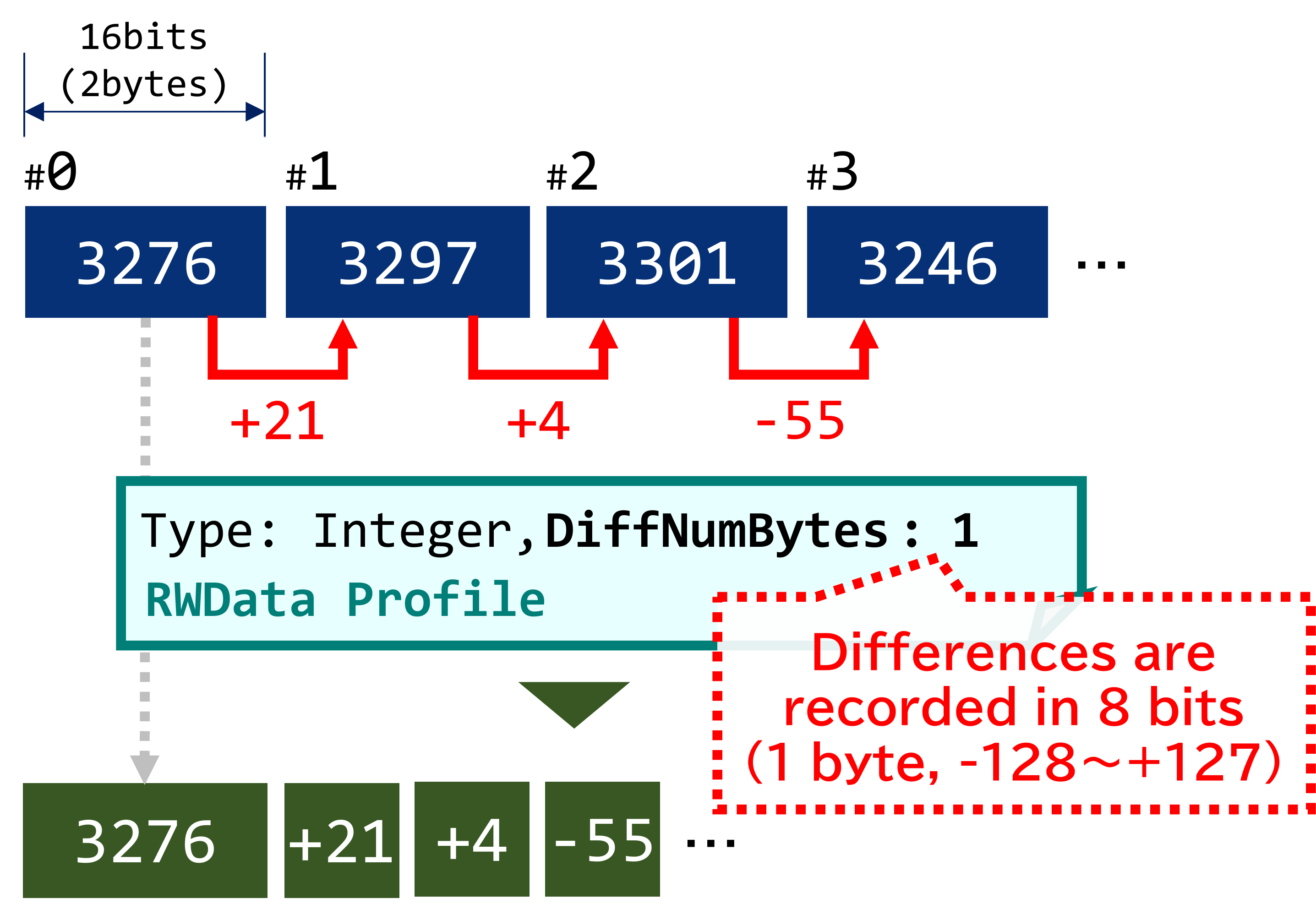}
    \caption{\textbf{Flexible Bytes Differential Encoding.}}
    \label{fig:flexible_bytes}
\end{figure}

\textbf{Flexible Bytes Differential Encoding}:
This method records the differences between continuous values. It is effective for properties where differences can be expressed using fewer bytes (\texttt{DiffNumBytes}), as illustrated in Fig.~\ref{fig:flexible_bytes}.
We used this method for partially sequential values that did not meet the threshold for Irregular Delta Record.

\begin{figure}[t]
    \centering
    \includegraphics[width=0.62\linewidth]{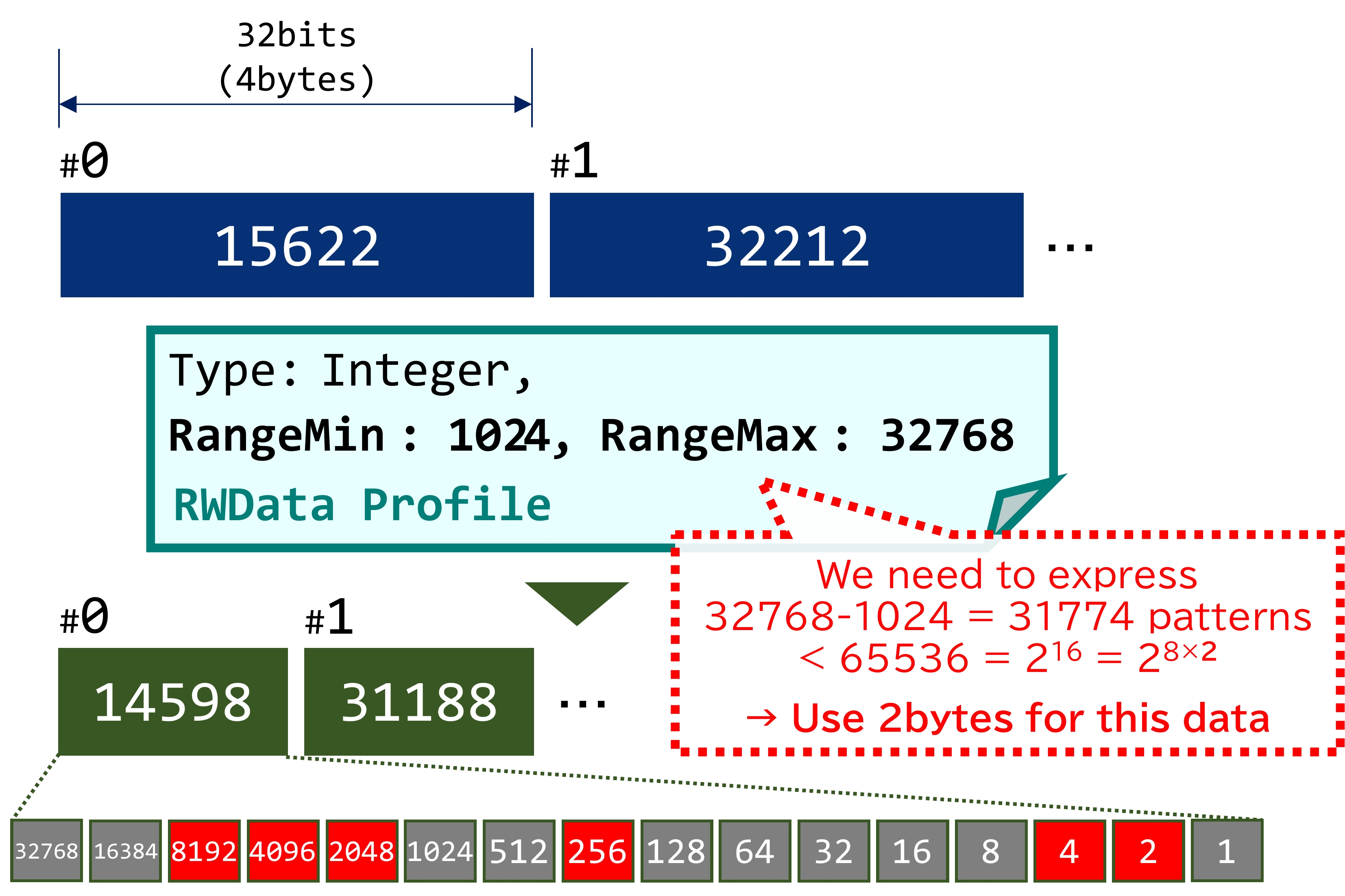}
    \caption{\textbf{Range Limited Encoding for random integer values.}}
    \label{fig:range_limited}
\end{figure}

\textbf{Range Limited Encoding}:
This technique encodes values based on their range (\texttt{RangeMin}, \texttt{RangeMax}), as shown in Fig.~\ref{fig:range_limited}. The number of bytes used for this encoding is automatically calculated as shown in Fig.~\ref{fig:range_limited}. Using this method, we can reduce the storage even for random values.

\paragraph{Compression Layers for Float Data List}
Float Data is often used within RWD to represent sensor measurements, coordinates, and similar values. Like Integer data, these floating-point values frequently exhibit specific characteristics in terms of their range or patterns. In this method, compression techniques suited to these characteristics are applied to optimize the handling of such Float Data, including Middle-out Compression, Decimal Places Limited Encoding, and Range Precision Limited Encoding.

\textbf{Middle-out Compression}:
Similar to integer values, we apply middle-out compression to float values. However, the arithmetic steps involved can introduce rounding errors, so the exact original values may not be recoverable; consequently, we regard this technique as inherently lossy.

\begin{figure}[t]
    \centering
    \includegraphics[width=0.65\linewidth]{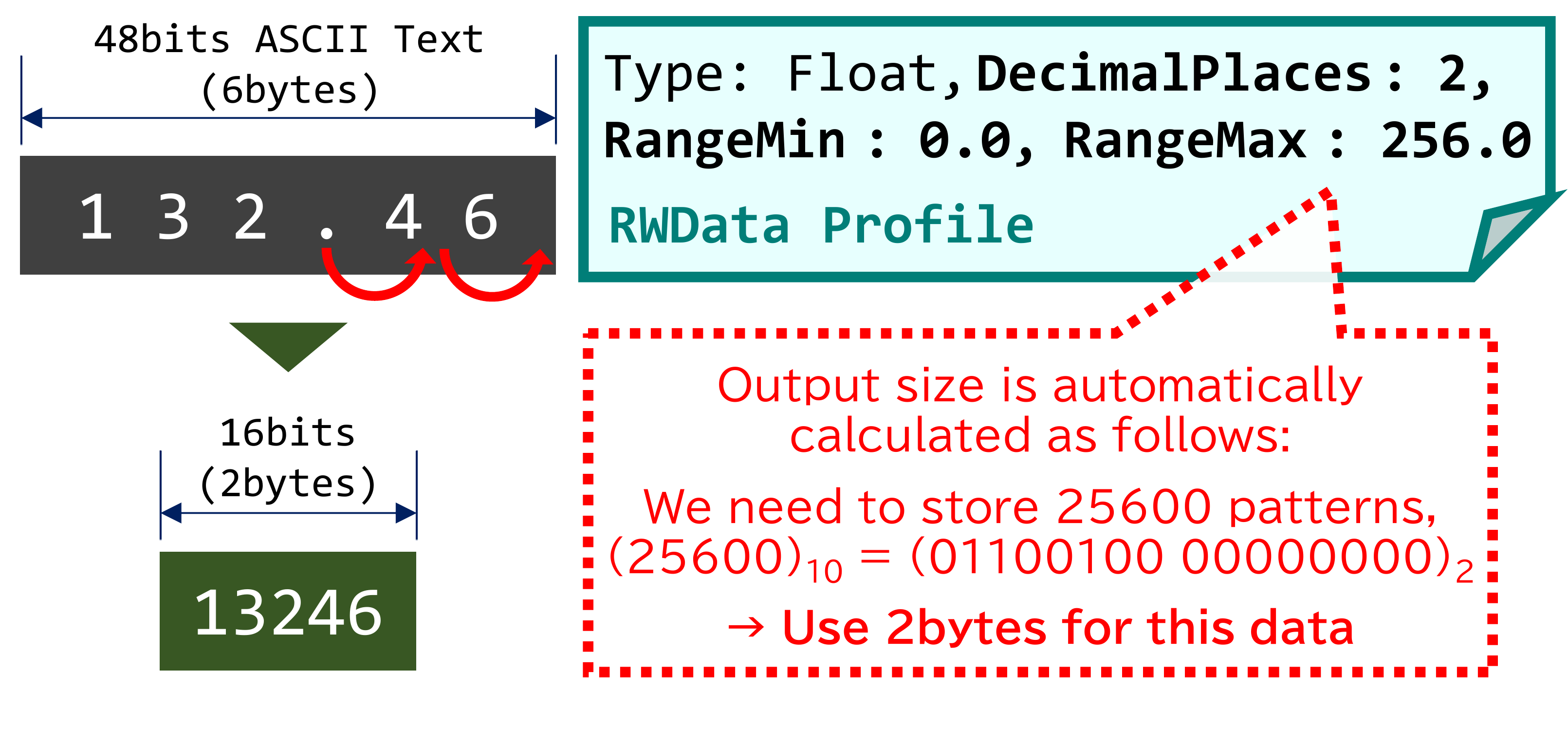}
    \caption{\textbf{Decimal Places Limited Encoding.}}
    \label{fig:decimal_places}
\end{figure}

\textbf{Decimal Places Limited Encoding}:
This technique limits the number of decimal places to a specified value (\texttt{DecimalPlaces}) and encodes each value as a multiplied integer value, as illustrated in Fig.~\ref{fig:decimal_places}.
By using the maximum \texttt{DecimalPlaces} present in the original Float sequence, lossless compression can be achieved. On the other hand, using a smaller \texttt{DecimalPlaces} value results in lossy compression, allowing for a higher compression ratio.

\begin{figure}[t]
  \begin{center}
      \includegraphics[width=0.65\linewidth]{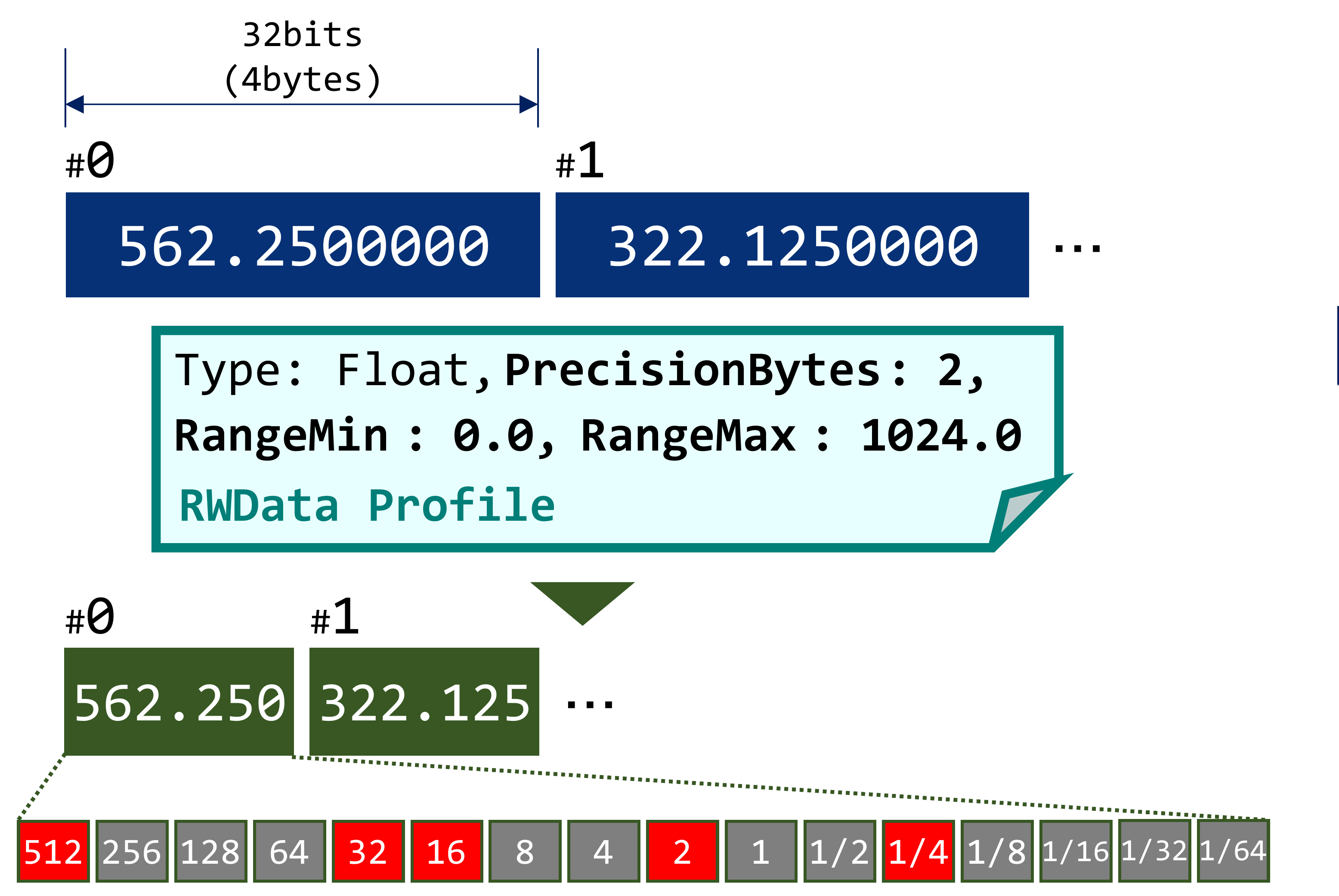}
      \caption{\textbf{Range Precision Limited Encoding.}}
      \label{fig:range_precision_limited}
  \end{center}
\end{figure}

\textbf{Range Precision Limited Encoding}:
This method is an extension of the Range Limited Encoding used for integers, adapted for float values. In addition to limiting the numerical range, it constrains precision by the number of bytes (\texttt{PrecisionBytes}) used for encoding. In the example shown in Fig.~\ref{fig:range_precision_limited}, a floating-point sequence is encoded within the range of 0.0 to 1024.0 using 2 bytes. In this case, the most significant bit represents a value of 512.0, followed by 256.0, 128.0, and so on, with the precision being 1/64 of the value represented by the least significant bit.

\paragraph{Compression Layer for String Data List}
For string data, traditional LZ-based compression methods are generally effective. However, when multiple distinct strings repeatedly appear within very long string data, LZ-based methods face limitations due to window size constraints. In RWDs, a large number of strings, such as device IDs or type indicators, often appear repeatedly, meaning that LZ-based methods are not always optimal. Therefore, we introduced the following layer.

\begin{figure}[t]
    \centering
    \includegraphics[width=0.7\linewidth]{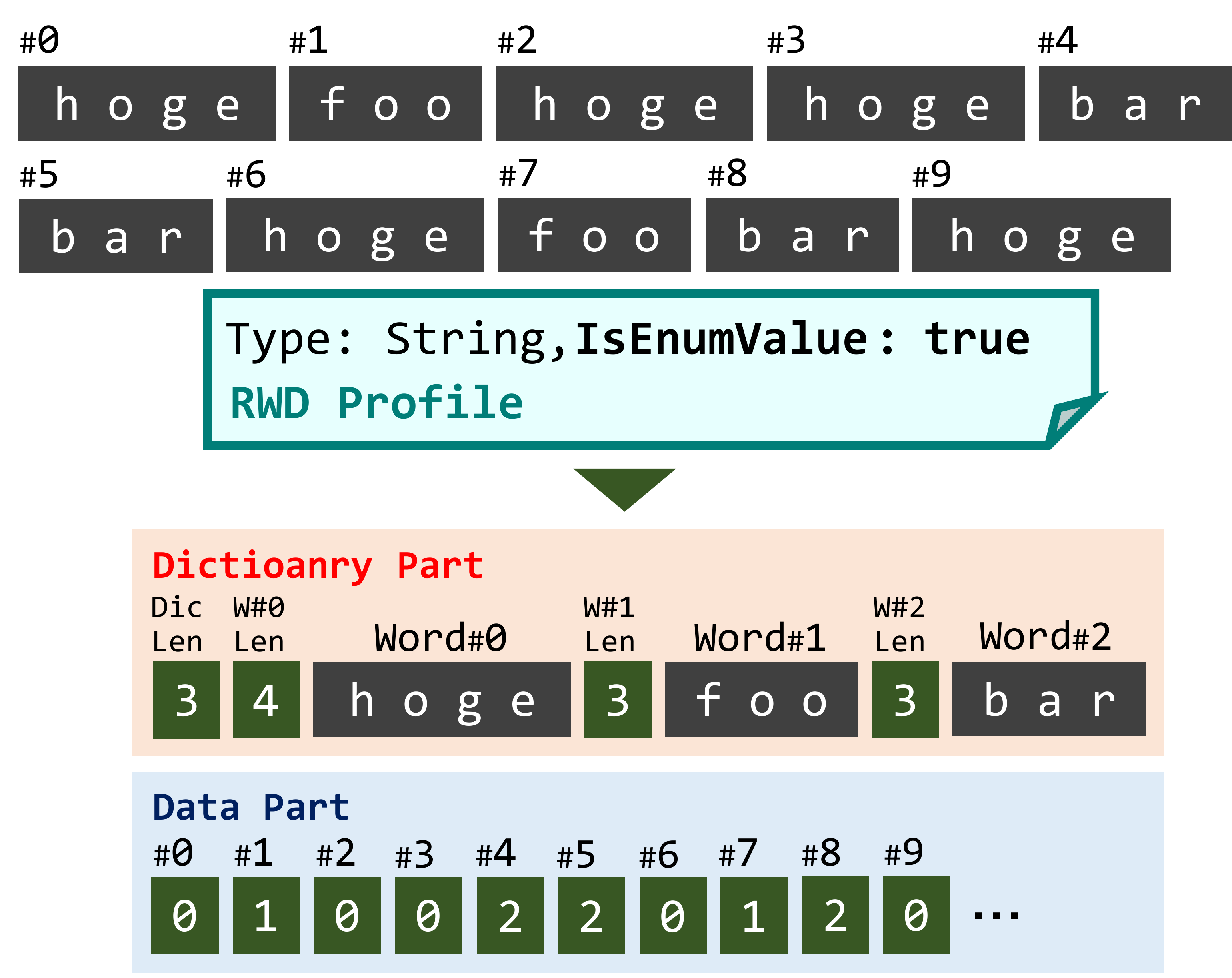}
    \caption{\textbf{Per-Value Dictionary Encoding for string data.}}
    \label{fig:dictionary_encoding}
\end{figure}

\textbf{Per-Value Dictionary Encoding}:
This approach creates a dictionary of all unique values in the string list and encodes them as indices, as shown in Fig.~\ref{fig:dictionary_encoding}.
Because this technique works as though the window size of an LZ-based method were expanded to cover the entire dataset, applying it to one long continuous string is computationally heavy. By contrast, when the input is a list that repeats many short strings, no token boundaries must be identified and the dictionary remains small, enabling the method to improve both processing speed and compression ratio.

\paragraph{Compression Layer for Datetime Data List}
Datetime Data is commonly used in RWD to represent a recorded time of each data. Similar to Integer Data, Datetime values often exhibit characteristics such as continuity and ranges. Additionally, in many RWD files, Datetime values are stored as strings representing dates and times, which can significantly reduce storage efficiency. In this method, Datetime Data is converted into numeric timestamps, as is common in many databases, and further optimized by constraining precision and range.

\begin{figure}[t]
    \centering
    \includegraphics[width=0.65\linewidth]{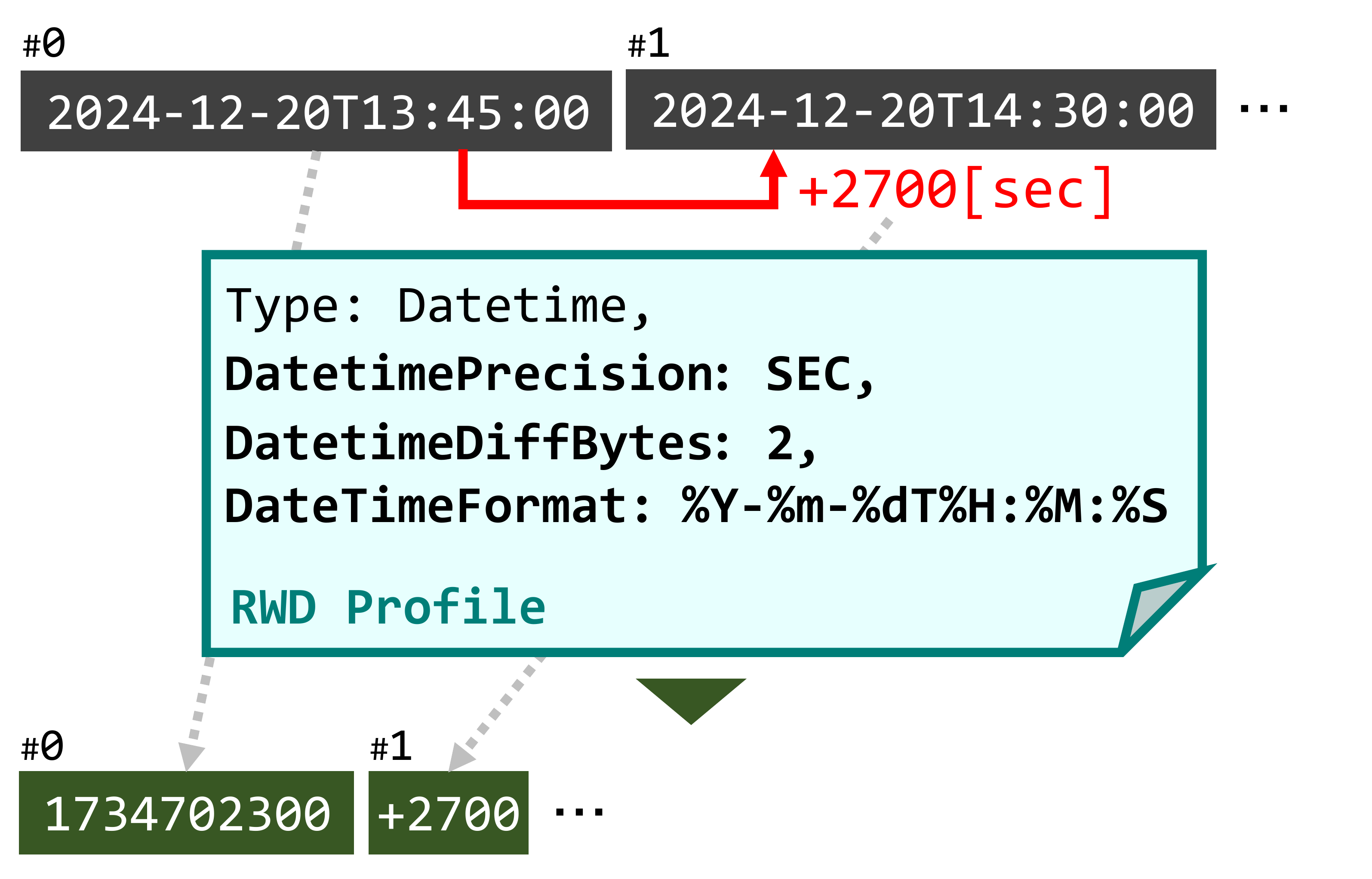}
    \caption{\textbf{Flexible Precision Timestamp Encoding.}}
    \label{fig:timestamp_encoding}
\end{figure}

\textbf{Flexible Precision Timestamp Encoding}:
This technique converts datetime strings into integers (timestamps) and stores differences between continuous timestamps, reducing storage size, as shown in Fig.~\ref{fig:timestamp_encoding}.

\subsubsection{SemantiPack Decompression Process}

The decompression process, which is roughly the reverse of compression, involves the following steps:
\begin{enumerate}
    \item Extract the archive and retrieve the compressed structural parts, remaining data, and RWD Profile.
    \item Decompress each structural part using the \texttt{xz} algorithm, followed by the respective compression layers based on the RWD Profile.
    \item Merge the decompressed structural parts with the remaining data to reconstruct the original dataset.
\end{enumerate}

\section{Experiments}

To validate the proposed method described in Section~\ref{sec:proposed_method}, we conducted experiments using both simulated Real-World Datasets (RWDs) and actual RWDs. The experimental setup and results are detailed below.

\subsection{Experimental Data}

\begin{table*}[t]
\centering
\caption{\textbf{Summary of Actual RWDs Used in the Experiment.}}
\label{tab:datasets}
\begin{tabular}{l|l|r|l|l}
\hline
\textbf{Dataset Name}         & \textbf{Format} & \multicolumn{1}{l|}{\textbf{Size}} & \textbf{Description}                        & \textbf{Reference}  \\ \hline\hline
air\_quality\_360            & csv            & 766.67KB      & Air pollutant observation data              & \cite{air_quality_360}  \\
appliances\_energy\_374      & csv            & 11.42MB       & Energy consumption data for appliances      & \cite{appliances_energy_prediction_374}  \\
beijing\_pm2\_5\_381         & csv            & 1.92MB        & PM2.5 observation data in Beijing           & \cite{beijing_pm2.5_381}  \\
centrair                     & csv            & 6.83MB        & People flow data at Chubu International Airport & \cite{10.1007/978-3-030-76063-2_41}  \\
global-fossil-MtCO2          & csv            & 2.82MB        & Global CO2 emissions                        & \cite{global-fossil-co2-emissions-by-country-2002-2022}  \\
global-fossil-percapita      & csv            & 2.45MB        & CO2 emissions by region                     & \cite{global-fossil-co2-emissions-by-country-2002-2022}  \\
global-fossil-sources        & csv            & 6.68MB        & Data sources of CO2 emissions                     & \cite{global-fossil-co2-emissions-by-country-2002-2022}  \\
global-salaries-salaries-c   & csv            & 3.04MB        & Salaries of data scientists worldwide       & \cite{global-salaries-in-ai-ml-data-science}  \\
higashiyama                  & csv            & 5.03MB        & People flow data in Higashiyama Zoo         & \cite{weko_217743_1}  \\
individual\_household\_235   & csv            & 126.8MB       & Household energy consumption data           & \cite{individual_household_electric_power_consumption_235}  \\
intel-berkeley               & csv            & 143.92MB      & IoT sensor data in an office environment    & \cite{intel-berkeley-research-lab-sensor-data}  \\
lottery-expenditures         & csv            & 415.06KB      & Expenditure data for Oregon Lottery         & \cite{lottery-expenditures-multi-year-report}  \\
metro\_interstate\_492       & csv            & 3.09MB        & Traffic and weather data for Minnesota stations & \cite{metro_interstate_traffic_volume_492}  \\
nisshin\_packer              & csv            & 11.37MB       & Environmental sensor data from garbage trucks & -  \\
online\_retail\_352          & csv            & 43.47MB       & Transaction data for UK online retailers    & \cite{online_retail_352}  \\
online\_retail\_ii\_502      & csv            & 43.47MB       & Transaction data for UK online retailers    & \cite{online_retail_ii_502}  \\
phones-2024                  & csv            & 1.03MB        & List of mobile phones on GSMArena.com       & \cite{phones-2024}  \\
power\_consumption\_849      & csv            & 4.03MB        & Energy consumption data for Tetouan City    & \cite{power_consumption_of_tetouan_city_849}  \\
sensor-fault                 & csv            & 2.46MB        & Sensor fault detection data                 & \cite{sensor-fault-detection-data}  \\
sensorfusion-smoke           & csv            & 1016.85KB     & Gas sensor data for smoke detection         & \cite{sensorfusion-smoke-detection-classification}  \\
shopping                     & csv            & 10.18MB       & Purchase data in Aichi Prefecture           & \cite{10.1007/978-3-031-34668-2_26}  \\
solar-power-Generation       & csv            & 4.61MB        & Power generation data for solar plants      & \cite{solar-power-generation-data}  \\
solar-power-Weather          & csv            & 281.1KB       & Weather data for solar plants               & \cite{solar-power-generation-data}  \\
flipkart-fashion-j           & json           & 78.89MB       & Product data from an Indian e-commerce site & \cite{flipkart-fasion-products-dataset}  \\
global-salaries-salaries-j   & json           & 15.04MB       & Salaries of data scientists worldwide       & \cite{global-salaries-in-ai-ml-data-science}  \\
newcastle\_sensors           & json           & 5.69MB        & Urban Observatory data from Newcastle University & \cite{newcastle_sensors}  \\
Weather                      & json           & 1.84MB        & Weather observation data                    & \cite{Weather}  \\ \hline
\end{tabular}
\end{table*}

For simulated data, we generated RWDs with specific data types and arrangements to evaluate each compression method systematically. The data types included Integer, Float, String, and Datetime, while the arrangements consisted of (Partially) Sequential, Random, Enumerated-Sequential, and Enumerated-Random patterns.

For actual RWDs, we used publicly available online RWDs as well as proprietary data in our lab. These RWDs include a variety of data, ranging from CSV and JSON formats, sizes from a few hundred KB to several hundred MB, and structures from simple lists to more complex hierarchical formats. A summary of these RWDs is presented in Table~\ref{tab:datasets}.

\subsection{RWD Profile Generation}

\begin{table}[t]
\centering
\caption{\textbf{List of LLMs Used in the Experiment.}}
\label{tab:models}
\begin{tabular}{l|l|c}
\hline
\textbf{Provider} & \textbf{Name} & \textbf{Input / Output Price\footnote{*}}  \\ \hline\hline
OpenAI & gpt-4o-mini-2024-07-18 & 0.150 / 0.60 \\ \hline
OpenAI & o3-mini-2025-1-31 & 1.100 / 4.40 \\ \hline
OpenAI & gpt-4o-2024-11-20 & 2.500 / 10.00 \\ \hline
Anthropic & claude-3-5-haiku-20241022 & 0.800 / 4.00 \\ \hline
Anthropic & claude-3-5-sonnet-20241022 & 3.000 / 15.00 \\ \hline
Anthropic & claude-3-7-sonnet-20250219 & 3.000 / 15.00 \\ \hline
Google & gemini-1.5-flash & 0.075 / 0.30 \\ \hline
Google & gemini-2.0-flash & 0.100 / 0.40 \\ \hline
Google & gemini-1.5-pro & 1.250 / 5.00 \\ \hline
\end{tabular}
\begin{tablenotes}
\item[1]1: The prices are displayed in U.S. dollars per million tokens as of March 7, 2025 \cite{openai_pricing,google_pricing,anthropic_pricing}.
\end{tablenotes}
\end{table}

In this experiment, we investigated whether RWD Profile for compressing RWDs can be generated using LLMs. To this end, we conducted experiments using our Structural Profile generation engine and LLMs in Table~\ref{tab:models}. The targeted Structural Profiles are all properties in Table~\ref{table:1} in Appendix~\ref{appendix-rwd}. The targeted Semantic Profiles consisted of the following four properties: \texttt{dbp:itemType}, \texttt{schema:unitText}, \texttt{dbp:VariableCharacteristicEnumeration}, and \texttt{dbp:dbpaDateTimeFormat}.

\subsection{Comparison Methods for SemantiPack}

The proposed method was compared against several compression and serialization techniques. The compression methods included bzip2, bzip3 \cite{BZip3}, gzip (Deflate \cite{DEFLATE-1.3}), xz (LZMA2 \cite{lzma_sdk}), Zstandard \cite{Zstandard}, and Apache Parquet \cite{Apache-Parquet}. Additionally, serialization techniques such as Amazon Ion \cite{amazon-ion} and JSON BinPack \cite{viotti2022benchmarkingjsonbinpack} were evaluated. However, since these serialization techniques alone do not significantly reduce file size, we combined them with xz compression for the experiments.

\subsection{Experiment Environment}

In this experiment, we utilized a desktop computer equipped with an Intel Core i9-12900K CPU and two DDR5-5600 48GB memory modules (96GB in total) as the main memory. The operating system installed on this desktop computer was Ubuntu 22.04.3. The versions of the archivers used in the experiments were as follows: bzip2 version 1.0.8, bzip3 version 1.5.1.r2, gzip version 1.10, xz version 5.2.5, zstd version 1.4.8, parquet-cli 1.15.2, ion version 0.9.1, and jsonbinpack version 1.1.5.

\subsection{Additional Notes on the Experiments}

\begin{itemize}
    \item For the generation of RWD Profiles, the experiments were conducted exclusively on actual RWDs.
    \item For lossy compression experiments, the parameters were configured so that the numerical error between pre- and post-compression values was within 0.01\%.
    \item To assess the performance of the proposed method, each operation was repeated 64 times to mitigate the effects of memory caching and OS-level processing biases, and the average and variance of the results were recorded.
    \item For compared methods, options for specifying compression ratios and parallel processing were set to achieve the highest compression ratio and maximum number of parallel processes.
    \item The evaluation of compression speed does not include the time required to generate the metadata (RWD Profile for SemantiPack and AVSC File for Apache Parquet). This is because the metadata can be reused for RWDs with the same data format, meaning it only needs to be generated once.
\end{itemize}

\section{Evaluation and Discussion}

\subsection{Evaluation Objectives}

The following objectives guide our study:
\begin{itemize}
    \item \textbf{EO1:} Can the developed system correctly generate Structural Profiles for RWD?
    \item \textbf{EO2:} Can LLMs accurately generate Semantic Profiles for RWD?
    \item \textbf{EO3:} Does SemantiPack achieve better compression ratios compared to conventional methods?
    \item \textbf{EO4:} How does SemantiPack perform concerning execution time and memory footprint?
\end{itemize}

These objectives validate both the automatic generation of RWD Profile and the effectiveness of SemantiPack.

\subsection{Evaluation of RWD Profile Generation}

\subsubsection{EO1: Accuracy of Structural Profile Generation}

In this evaluation, in addition to the RWDs listed in Table~\ref{tab:datasets}, we experimented with the automatic generation of Structural Profiles using an additional RWD, \emph{flipkart-fashion-c} (the CSV version of \emph{flipkart-fashion-j} \cite{flipkart-fasion-products-dataset}). As a result, out of the 28 RWDs in total, the Structural Profile was successfully generated for 27 RWDs in Table~\ref{tab:datasets}, excluding \emph{flipkart-fashion-c}. This corresponds to a success rate of 96.4\%, indicating that the automatic Structural Profile generation process works effectively for almost all RWDs.

The only failure occurred with the \emph{flipkart-fashion-c} dataset, whose file was saved in Shift-JIS but mistakenly identified as UTF-8 because it contained only a few Shift-JIS-specific byte sequences (\texttt{0x81 0x66}). Aside from such rare encoding edge cases, Structural Profile generation succeeded for all other RWDs.

For comparison, we applied Apache Parquet’s convert-csv utility to create AVSC metadata for the same 24 CSV datasets. The tool produced a valid schema for only 9 files out-of-the-box; in the other 15 cases, it failed because Parquet disallowed certain column names and mistakenly treated header-less CSVs. Even among the automatically generated schemas, 8 files later triggered compression errors because data types were inferred from a small sample rather than the full file. Our RWD Profile generator avoids these mistakes by inspecting every record, albeit at a performance cost. Although all CSVs could eventually be compressed after renaming columns, passing file-specific options, or manually editing the AVSC, these extra steps highlight that Parquet’s convert-csv imposes substantially more metadata-preparation effort than the RWD Profile generator tailored to heterogeneous RWDs.

\subsubsection{EO2: Accuracy of Semantic Profile Generation using LLMs}

\begin{figure*}[t]
    \centering
    \includegraphics[width=\linewidth]{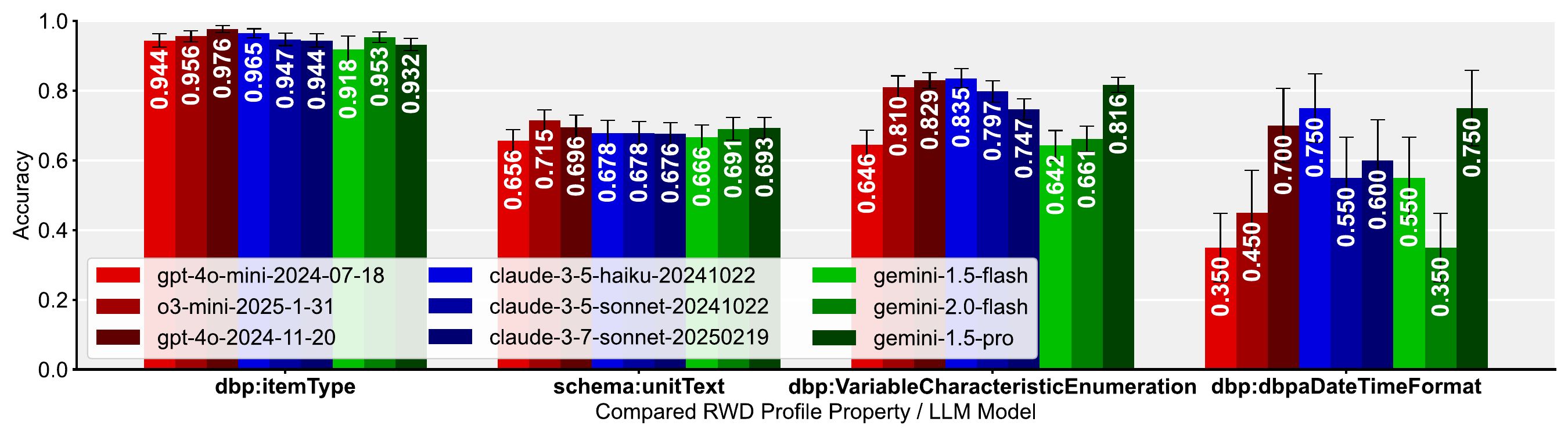}
    \caption{\textbf{Accuracy of Semantic Profile generation using LLMs.}}
    \label{fig:semantic_accuracy}
\end{figure*}

The accuracy of Semantic Profiles was evaluated by comparing the metadata generated for each property in the \texttt{@graph} section with human-provided metadata. The accuracy for each LLM and metadata property was calculated as the number of properties where the correct metadata matched the LLM's output, divided by the total occurrences of the metadata across all RWDs. Additionally, to assess the variation across different RWDs, we computed the accuracy at each RWD level and calculated the standard error.

As shown in Fig.~\ref{fig:semantic_accuracy}, the semantic type of data field variables (\texttt{dbp:itemType}) was estimated at an accuracy of over 90\% across all LLMs. In contrast, the scale of variables (\texttt{dbp:VariableCharacteristicEnumeration})\\was estimated at an accuracy of around 80\% for high-performance LLMs from each company, while the unit of data field variables (\texttt{schema:unitText}) remained at approximately 70\%. This relatively lower accuracy is likely due to the inherent difficulty in determining the scale or unit of certain variables solely from the data, even for humans. Additionally, while GPT-4 demonstrated semantically correct outputs for \texttt{schema:unitText}, it frequently generated codes not included in the UN/CEFACT Common Codes for Units of Measure Used in International Trade \cite{un-cefact-common-code}, such as using "DEG" instead of "DD" for latitude/longitude units. The datetime format of data field variables (\texttt{dbp:dbpaDateTimeFormat}) exhibited significant variations in accuracy across LLMs. Common errors included wrong order of month and day, as well as inconsistencies in zero-padding. Notably, for OpenAI and Google's LLMs, higher-cost LLMs tended to achieve better accuracy than their lower-cost counterparts, whereas such a trend was not observed for Anthropic's LLMs.

Although fine-tuning can improve accuracy, the rapid arrival of stronger LLMs makes it more practical to keep the system flexible so we can swap the underlying model freely, so we designed SemantiPack accordingly and deferred fine-tuning to future work. We also tested several prompt variants and adopted the best-performing prompt/structured-output pair (see Appendix~\ref{appendix-prompt-examples}). As LLMs gain larger context windows, enabling more examples per query, we expect additional gains in Semantic Profile accuracy.

\subsection{Evaluation of SemantiPack}

\subsubsection{EO3: Compression Ratio}

\paragraph{Evaluation Using Simulated RWDs}

The experiments using simulated RWDs were conducted using a total of 30 distinct data patterns, which were categorized into four primary data types and 26 subcategories based on their data types and arrangements.

The primary data types used in the experiments were:
\begin{itemize}
    \item \texttt{INT} (Integer),
    \item \texttt{FLOAT} (Floating-point value),
    \item \texttt{STRING},
    \item \texttt{DATETIME}.
\end{itemize}

\begin{figure*}[]
  \begin{center}
      \includegraphics[width=\linewidth]{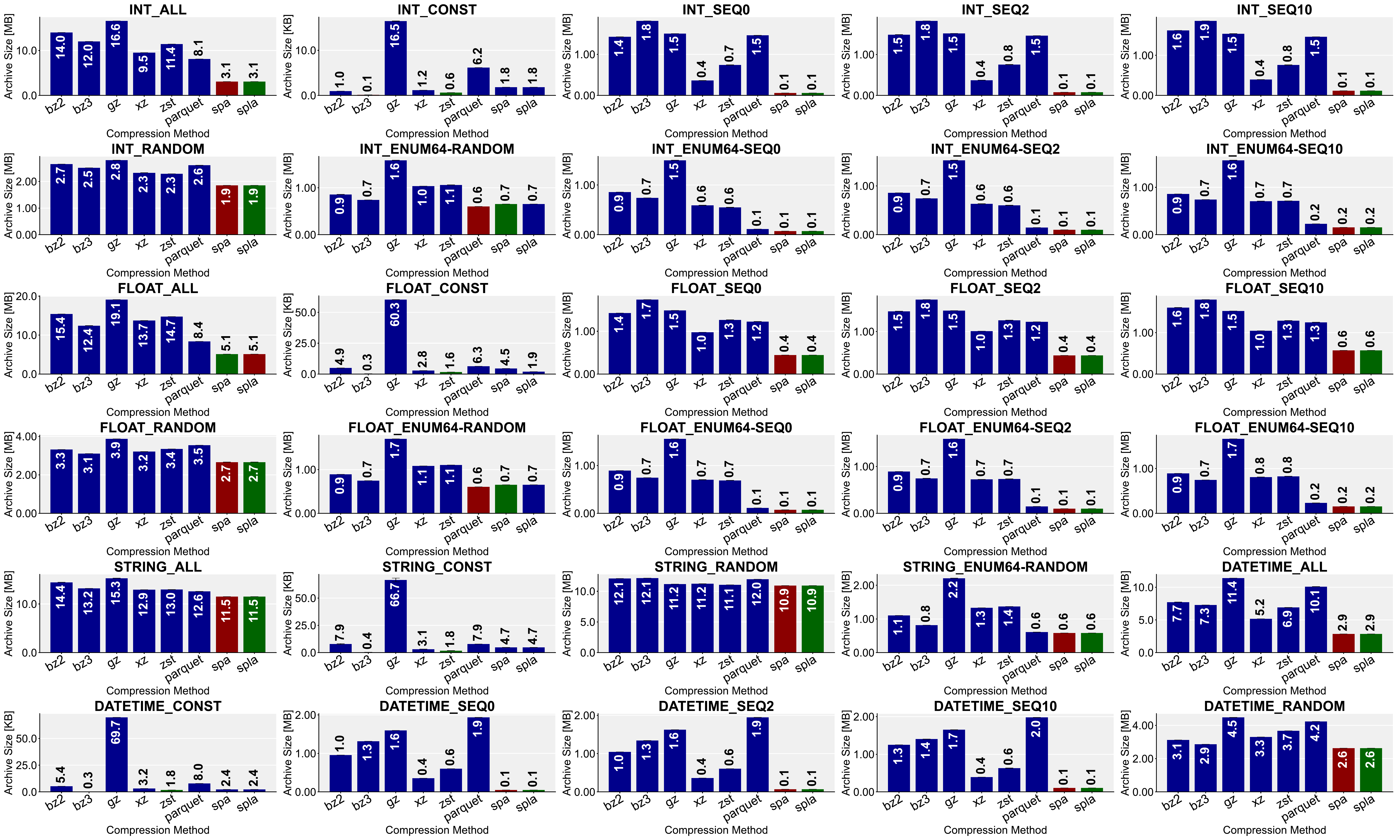}
      \caption{\textbf{Comparison of compressed size of simulated RWDs.}}
      \label{fig:simulated_compression}
  \end{center}
\end{figure*}

The following nine data arrangements were designed to emulate patterns commonly observed in RWDs:
\begin{itemize}
    \item \texttt{CONST}: Datasets with four columns, where all values in a column are the same value.
    \item \texttt{SEQ0}: Datasets with four columns of sequential values. Each column has duplicate sequential values (e.g., 1, 2, \textbf{3, 3}, 4, 5) occurring with probabilities of 0\%, 1\%, 25\%, and 90\%. \texttt{STRING} data is excluded.
    \item \texttt{SEQ2}: Datasets with four columns of sequential values, where 2\% of sequential values are skipped (e.g., 1, 2, \textbf{3, 5}, 6, 7). Duplicate values occur with the same probabilities as \texttt{SEQ0}. \texttt{STRING} data is excluded.
    \item \texttt{SEQ10}: Datasets with four columns of sequential values, where 10\% of all values are skipped. Duplicate values occur with the same probabilities as \texttt{SEQ0}. \texttt{STRING} data is excluded.
    \item \texttt{RANDOM}: Datasets with four columns, where all values are random.
    \item \texttt{ENUM64-RANDOM}: Datasets with four columns, where all values are random but limited to 64 unique values. \texttt{DATETIME} data is excluded.
    \item \texttt{ENUM64-SEQ0}: Datasets with the same sequential arrangements as \texttt{SEQ0}, but the values are limited to 64 unique values. \texttt{STRING} and \texttt{DATETIME} data are excluded.
    \item \texttt{ENUM64-SEQ2}: Datasets with the same sequential arrangements as \texttt{SEQ2}, but the values are limited to 64 unique values. \texttt{STRING} and \texttt{DATETIME} data are excluded.
    \item \texttt{ENUM64-SEQ10}: Datasets with the same sequential arrangements as \texttt{SEQ10}, but the values are limited to 64 unique values. \texttt{STRING} and \texttt{DATETIME} data are excluded.
\end{itemize}
In addition, for each type, the arrangement labeled as \texttt{ALL} represents the aggregate results including the nine arrangements above. Therefore, \texttt{ALL} corresponds to the average performance within each data type.

\begin{figure*}[]
  \begin{center}
      \includegraphics[width=\linewidth]{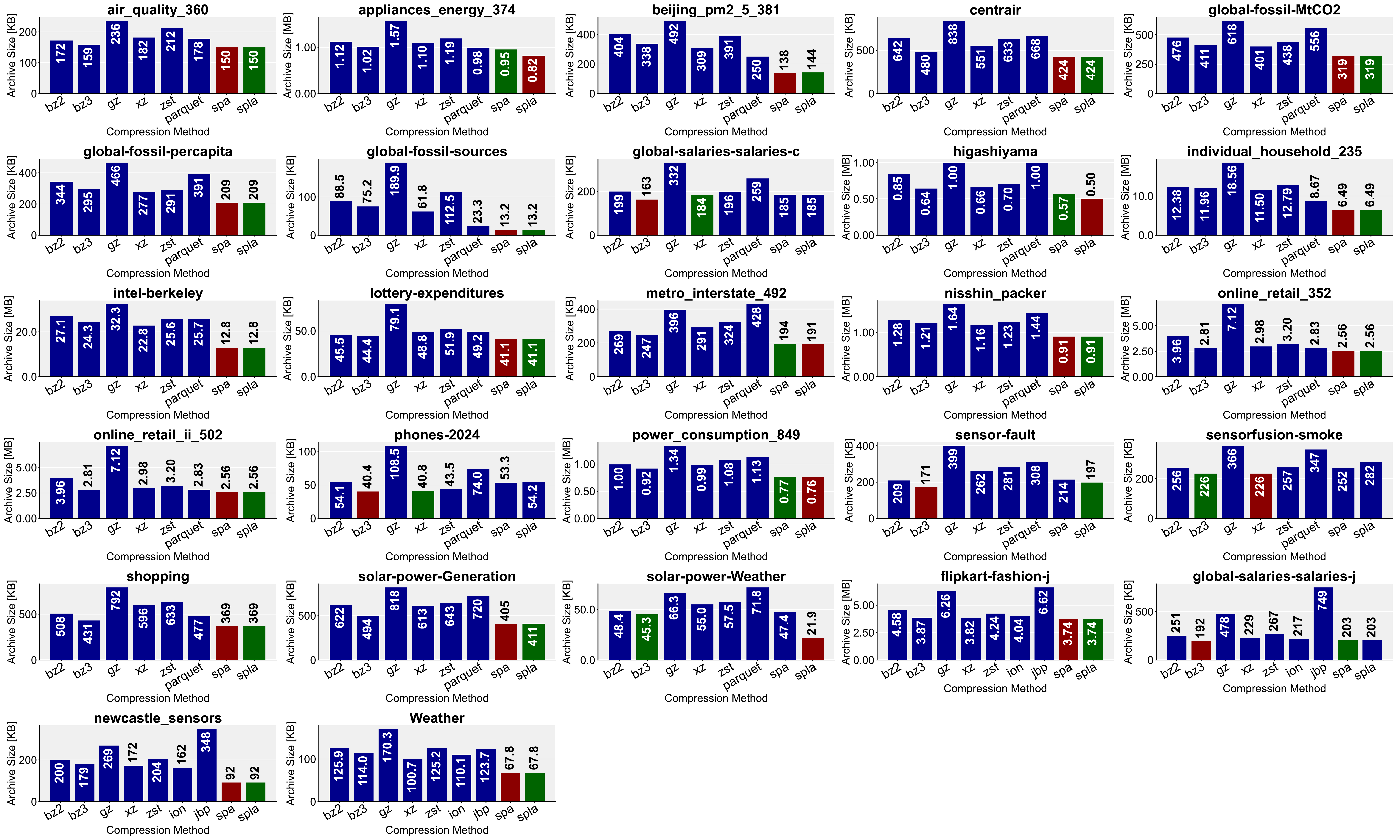}
      \caption{\textbf{Comparison of compressed size of actual RWDs.}}
      \label{fig:real_compression}
  \end{center}
\end{figure*}

Fig.~\ref{fig:simulated_compression} shows the experiment results.
The titles of the graphs in the Fig.~\ref{fig:simulated_compression} follow the naming convention \texttt{type\_arrangement}, indicating the data type and arrangement, respectively.
Fig.~\ref{fig:simulated_compression} shows that the SemantiPack (spa: lossless; spla: lossy) achieved the smallest archive sizes for most patterns. For \texttt{INT} and \texttt{FLOAT} data, numerical encoding layers effectively reduced archive sizes. Continuous values in \texttt{INT}, \texttt{FLOAT}, and \texttt{DATETIME} types benefited from exception-based encoding, further improving compression. Additionally, \texttt{ENUM64-} patterns consistently achieved favorable results across all data types. On the other hand, random string datasets and constant data saw little improvement, as their lack of data regularity limited the effectiveness of the proposed layers.

\paragraph{Evaluation Using Actual RWDs}

We also evaluated compression sizes for the 27 actual RWDs in Table~\ref{tab:datasets} for which we successfully created RWD Profiles.
Compressed sizes for RWDs are shown in Fig.~\ref{fig:real_compression}. Among the 27 datasets, SemantiPack achieved the smallest size for 21 RWDs in lossless compression (spa) and for 22 RWDs when including lossy compression (spla). The RWDs that did not achieve the smallest size had the following characteristics:
\begin{itemize}
    \item Smaller sizes (typically less than 15 MB).
    \item RWDs dominated by long, random strings (e.g., \emph{phones-2024}).
    \item RWDs with a high proportion of constant columns (e.g., \emph{sensor-fault}, \emph{solar-power-Weather}).
\end{itemize}

\begin{figure}[]
  \centering
  \begin{subfigure}{0.495\linewidth}
    \centering
    \textsf{\textmd{\tiny~~~~~~~~~CSV}} \\
    \includegraphics[width=\linewidth]{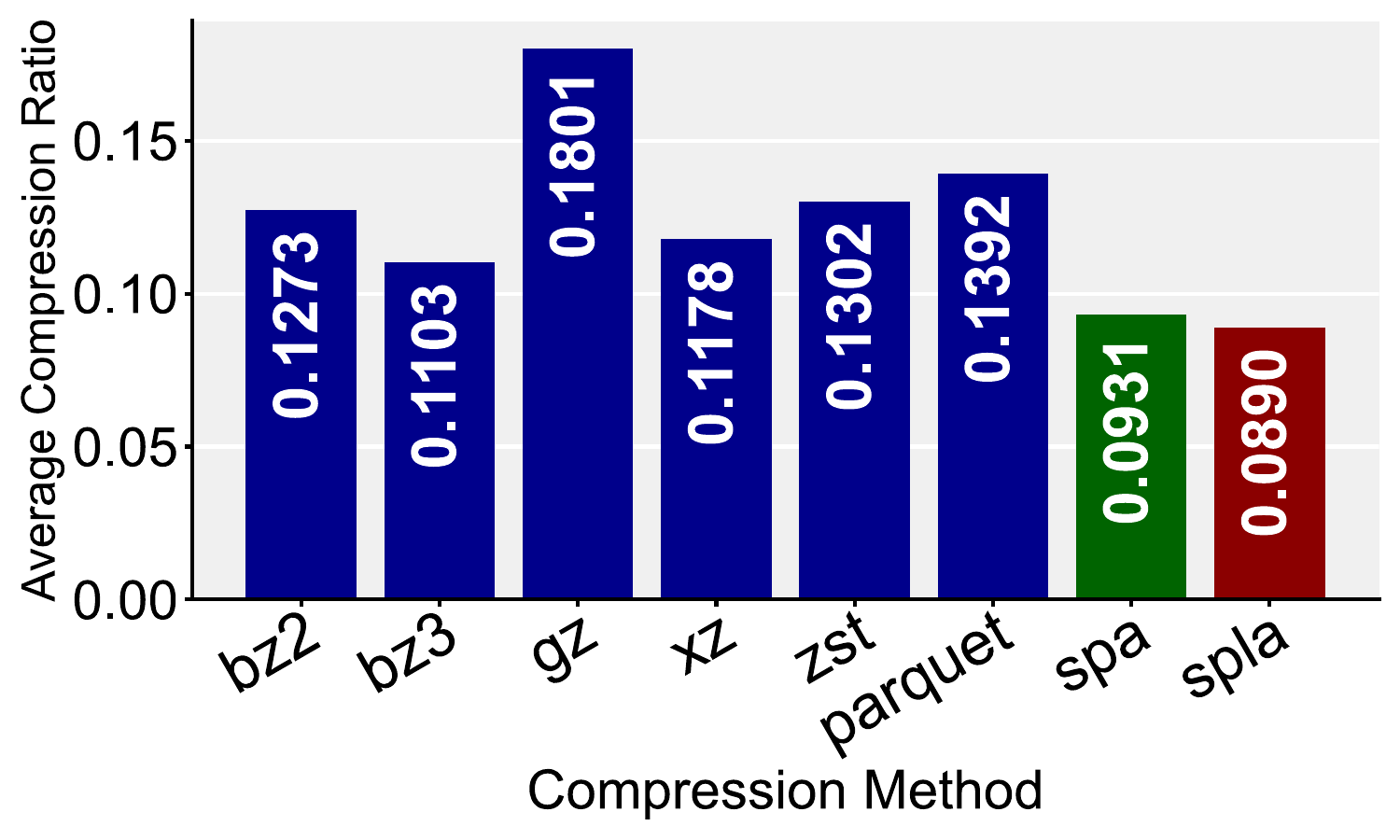}
  \end{subfigure}
  \hfill
  \begin{subfigure}{0.495\linewidth}
    \centering
    \textsf{\textmd{\tiny~~~~~~~~~JSON}} \\
    \includegraphics[width=\linewidth]{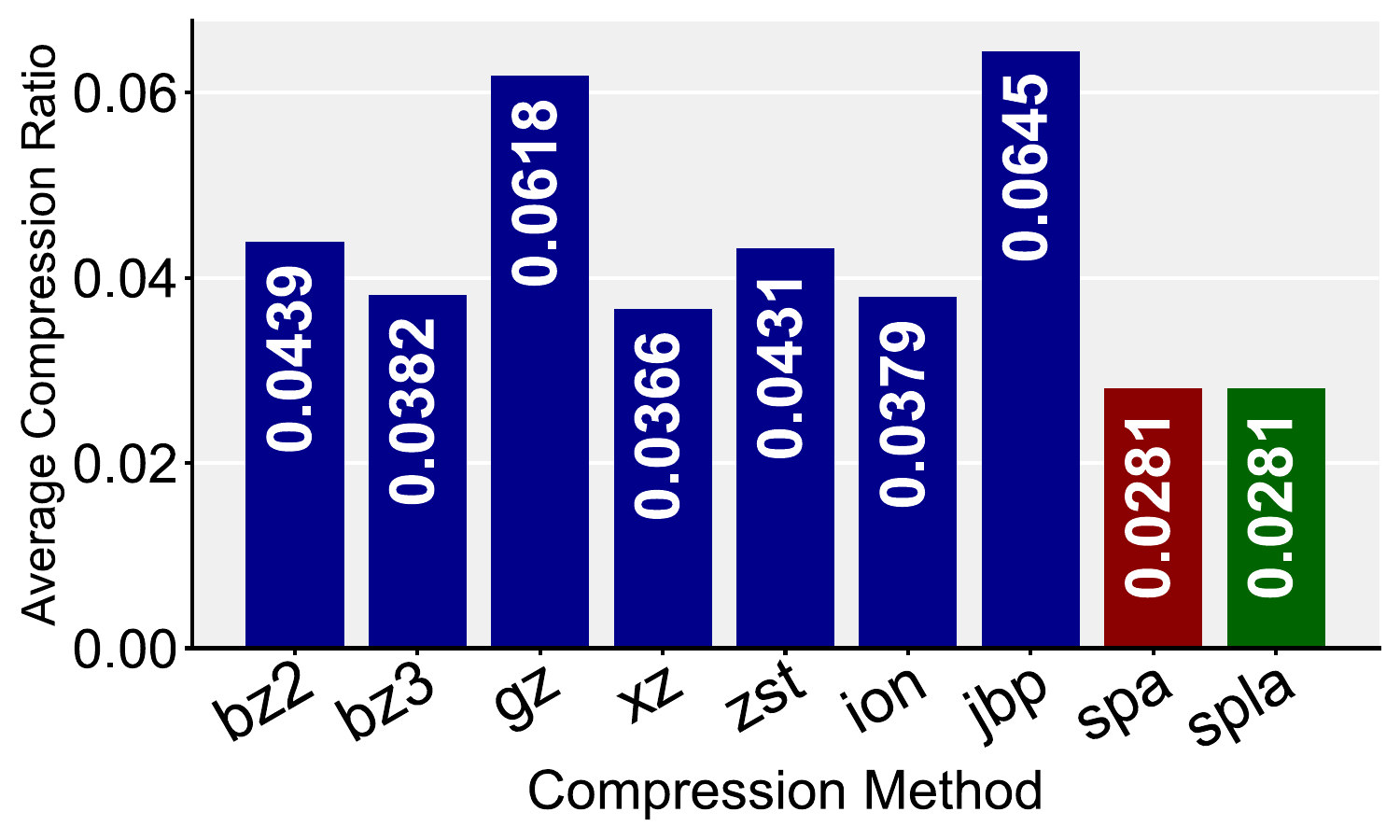}
  \end{subfigure}
  \caption{\textbf{Comparison of averaged compression ratio on actual RWDs.}}
  \label{fig:real_ratio_avg}
\end{figure}

The average compression ratios were calculated separately for JSON and CSV files to evaluate the effectiveness of the proposed method compared to conventional methods, shown in Fig.~\ref{fig:real_ratio_avg}. The results are as follows:

\begin{itemize}
    \item \textbf{Average Compression Ratio for CSV files:} The proposed method improved the compression ratio by 15.6\% compared to \texttt{bzip3}. Furthermore, using SPLA, the improvement reached 19.3\%.
    \item \textbf{Average Compression Ratio for JSON files:} The proposed method improved the compression ratio by 23.2\% compared to \texttt{xz}.
\end{itemize}

Therefore, SemantiPack achieves better compression ratios than conventional methods for many RWDs. However, SemantiPack is less effective for small RWDs (under a few megabytes) or those primarily containing textual data, where conventional methods may perform better.

\subsubsection{EO4: Execution Time and Memory Consumption}

\paragraph{Compression Speed}
 
\begin{figure}[]
  \begin{center}
      \includegraphics[width=\linewidth]{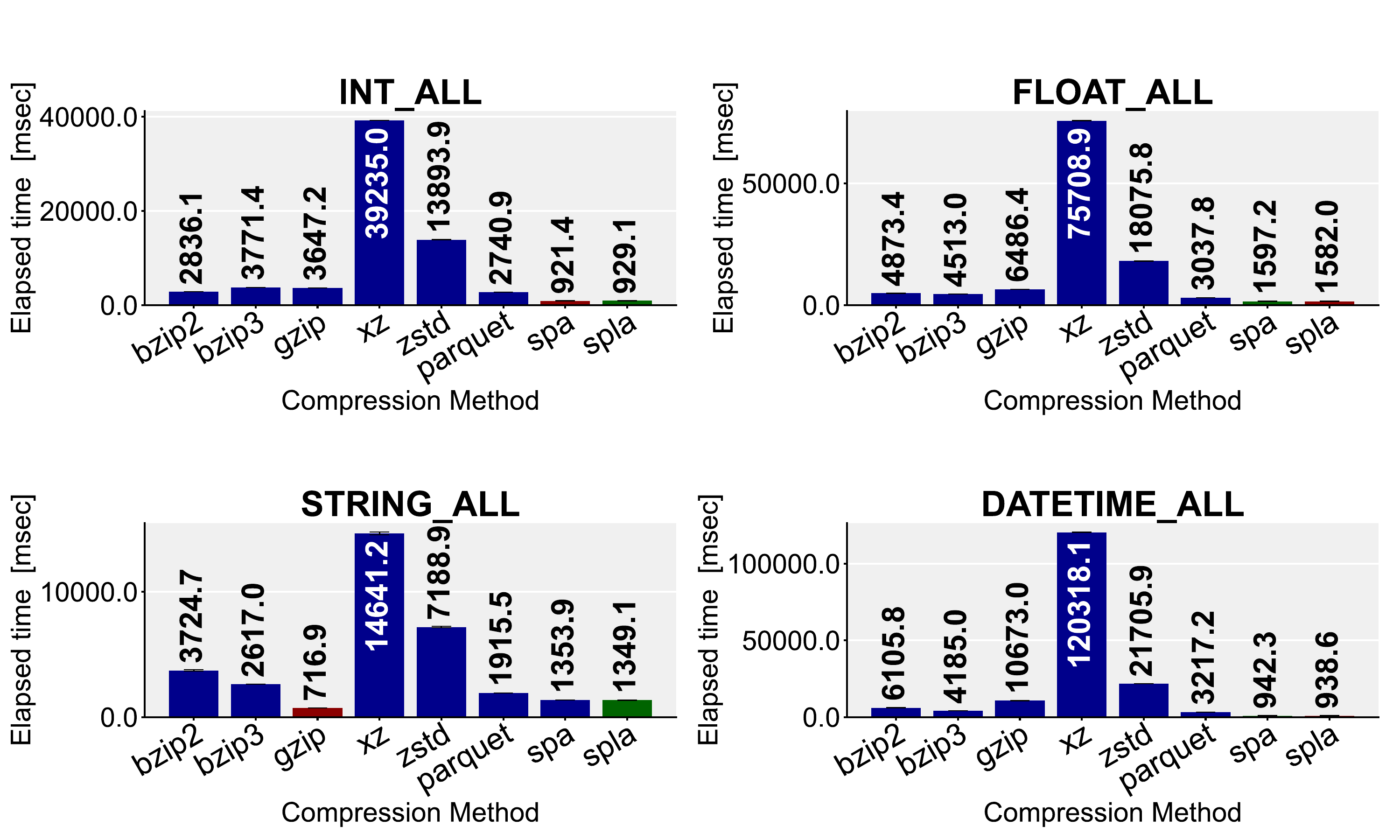}
      \caption{\textbf{Comparison of compression speed of simulated RWDs.}}
      \label{fig:gen_c_Elapsed}
  \end{center}
\end{figure}

\begin{figure}[t]
  \begin{center}
      \includegraphics[width=0.65\linewidth]{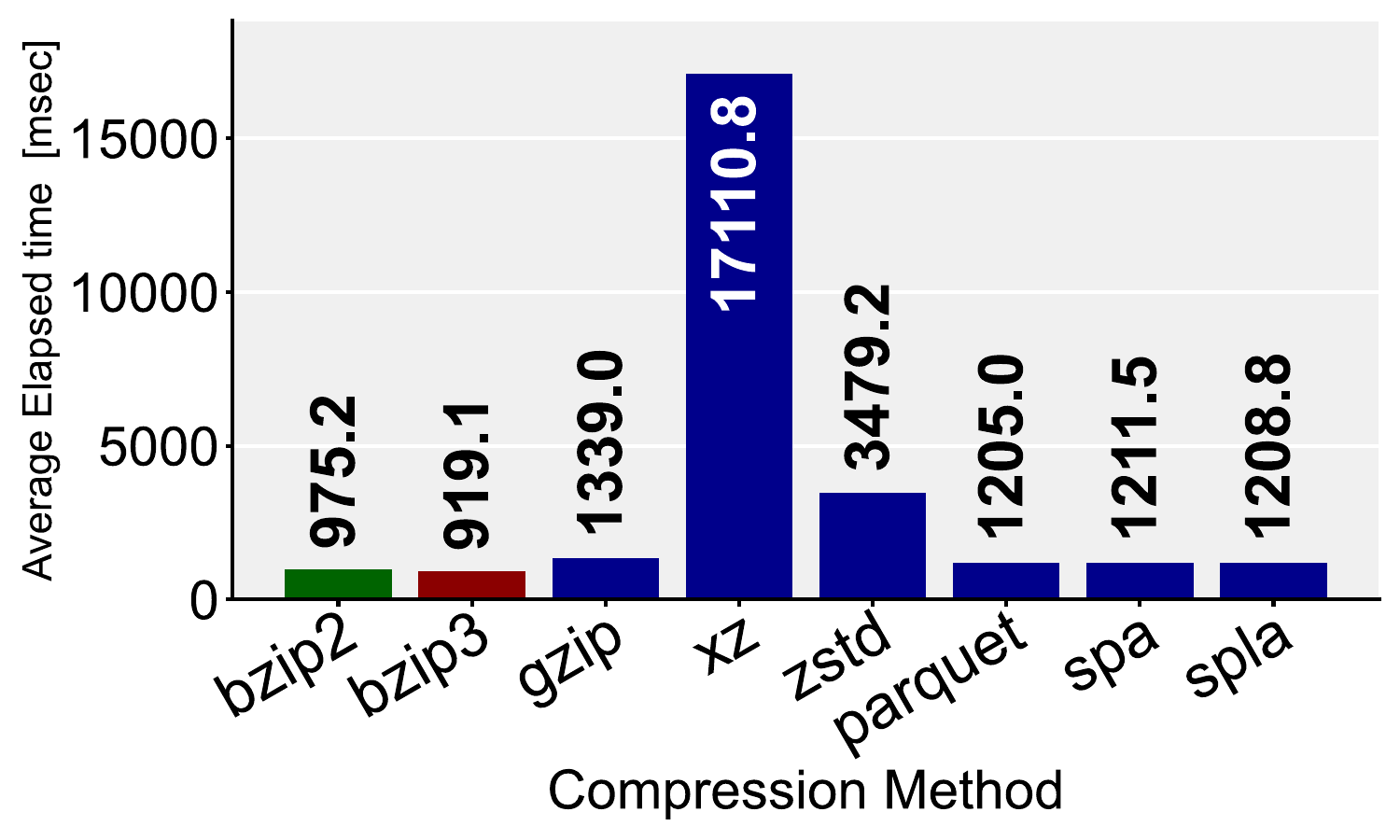}
      \caption{\textbf{Comparison of averaged compression speed of actual RWDs.}}
      \label{fig:real_c_Elapsed_avg}
  \end{center}
\end{figure}

The compression speed is illustrated in Fig.~\ref{fig:gen_c_Elapsed} and \ref{fig:real_c_Elapsed_avg}. From the results shown in Fig.~\ref{fig:gen_c_Elapsed}, it was found that the proposed method achieved the fastest compression speeds for many data types in RWDs. These outcomes can be attributed to the following factors.
First, LZ-based compression methods require additional time to generate dictionaries during compression. In contrast, SemantiPack utilizes the structure of the RWD, which significantly reduces compression time.
Second, because Integers, Floats, and Datetimes appear as text in CSV/JSON, LZ-based compressors treat them as plain strings. However, SemantiPack converts these values into numerical formats before compression, reducing the amount of data to be processed, which results in faster processing.
Finally, the ability to process data fields in parallel also contributed to faster compression.

On the other hand, the results in Fig.~\ref{fig:real_c_Elapsed_avg} revealed that for actual RWDs, SemantiPack had a similar speed to gzip and Parquet. Similar to the evaluation of compression ratios, these results suggest that when the original data size is small, the structural decomposition and application of compression layers using the RWD Profile may introduce overhead, reducing the benefits of SemantiPack.

\paragraph{Decompression Speed}

\begin{figure}[t]
  \begin{center}
      \includegraphics[width=\linewidth]{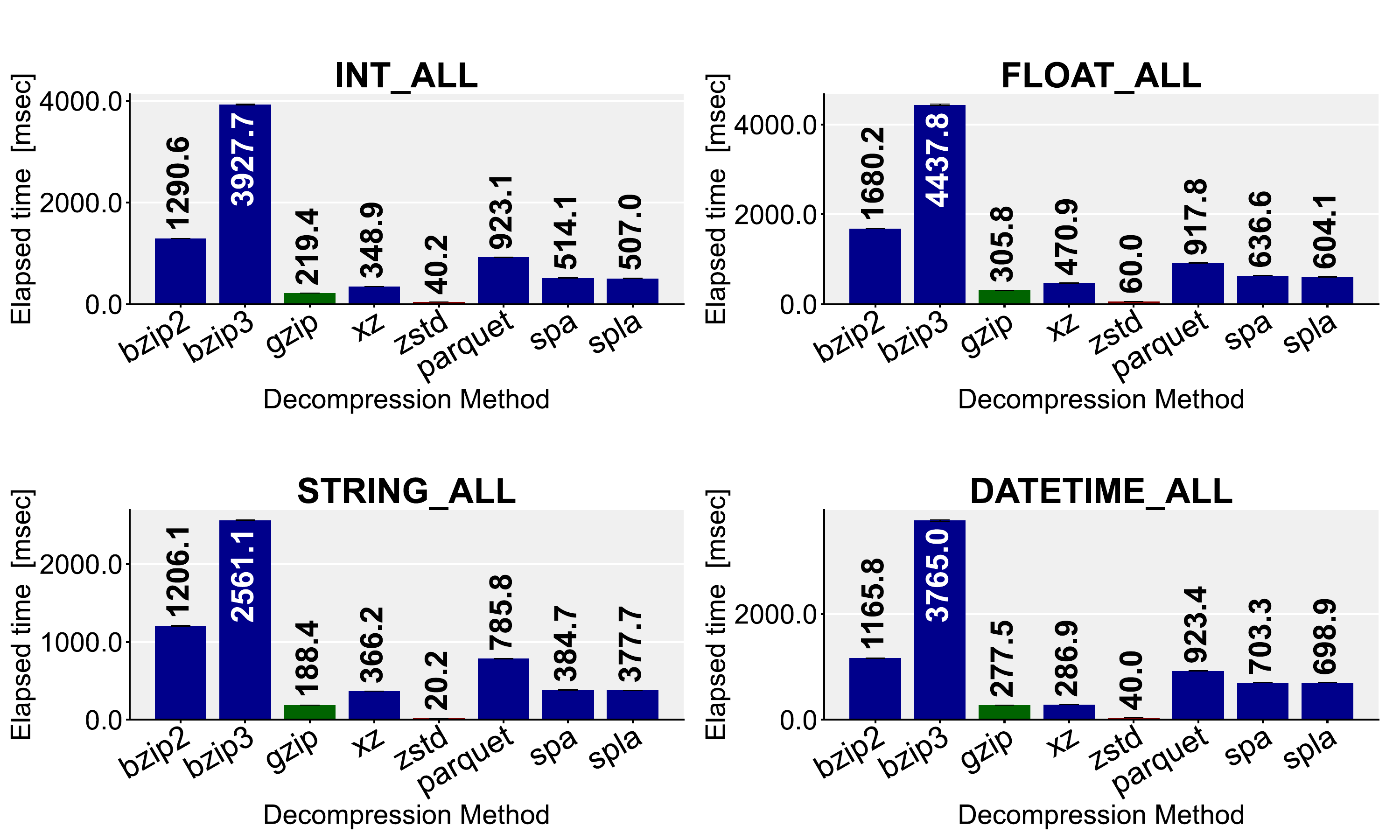}
      \caption{\textbf{Comparison of decompression speed of simulated RWDs.}}
      \label{fig:gen_d_Elapsed}
  \end{center}
\end{figure}

\begin{figure}[t]
  \begin{center}
      \includegraphics[width=0.65\linewidth]{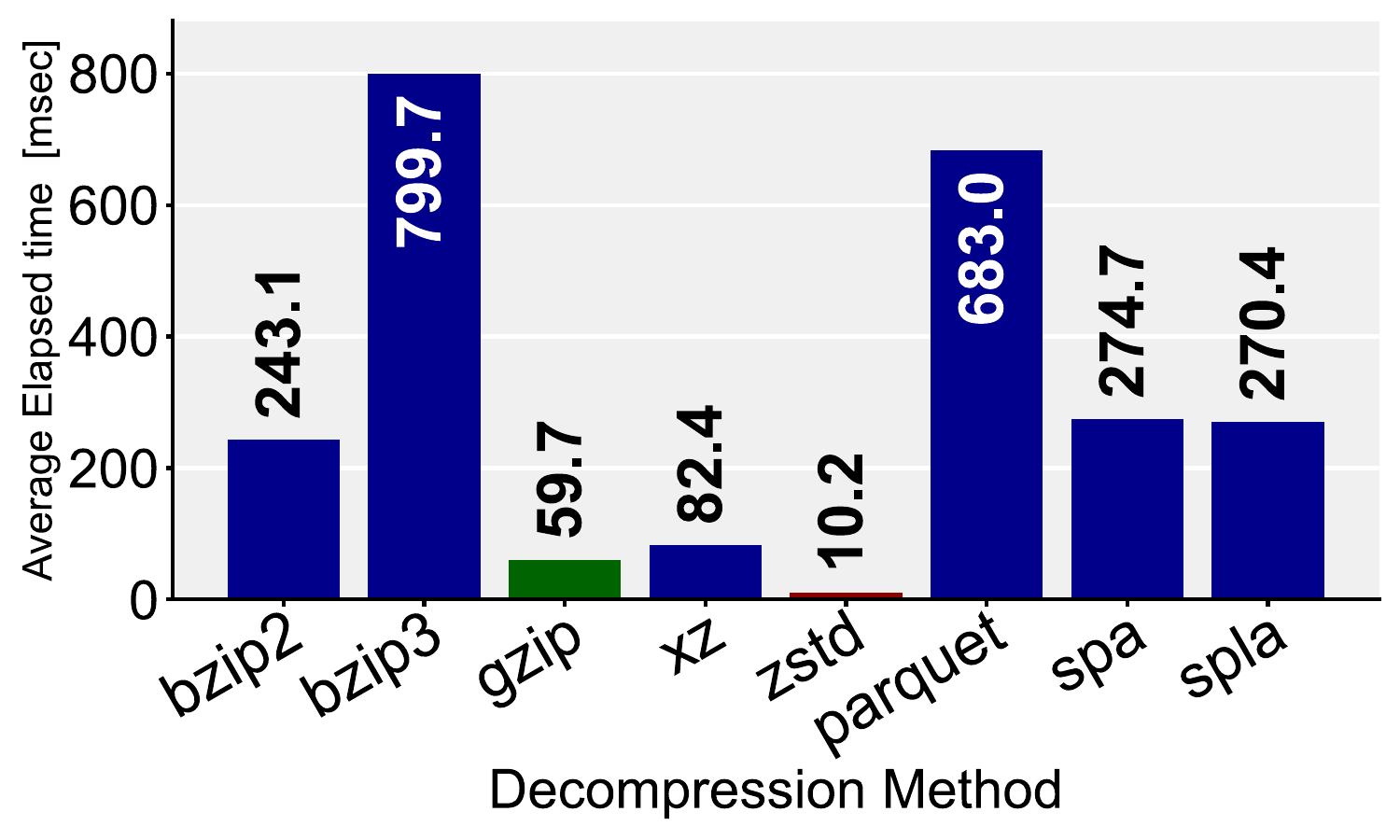}
      \caption{\textbf{Comparison of averaged decompression speed of actual RWDs.}}
      \label{fig:real_d_Elapsed_avg}
  \end{center}
\end{figure}

The decompression speed of SemantiPack sit in the middle in other methods.
As shown in Fig.~\ref{fig:gen_d_Elapsed} and \ref{fig:real_d_Elapsed_avg}, SemantiPack was faster than bzip3 and Parquet, almost equivalent to bzip2, yet remained several-fold slower than the very-fast methods like gzip, xz, and zstd.
This is because most LZ-based compression methods do not require complicated calculations such as dictionary generation during decompression, contributing to faster speeds. In contrast, SemantiPack requires parsing the Data Profile and merging data during reconstruction, making the process more complex and slower.

However, SemantiPack achieved speeds approximately three times faster than bzip3, which had the next best compression ratio after Semantipack. The ability of SemantiPack to facilitate parallel processing significantly contributed to its decompression speed.
While slightly slower than some LZ-based methods, the decompression speed of SemantiPack is practical for real-world applications.

\paragraph{Maximum Memory Usage}

\begin{figure}[t]
  \centering
  \begin{subfigure}{0.495\linewidth}
    \centering
    \textsf{\textmd{\tiny~~~~~~~~Compression}} \\
    \includegraphics[width=\linewidth]{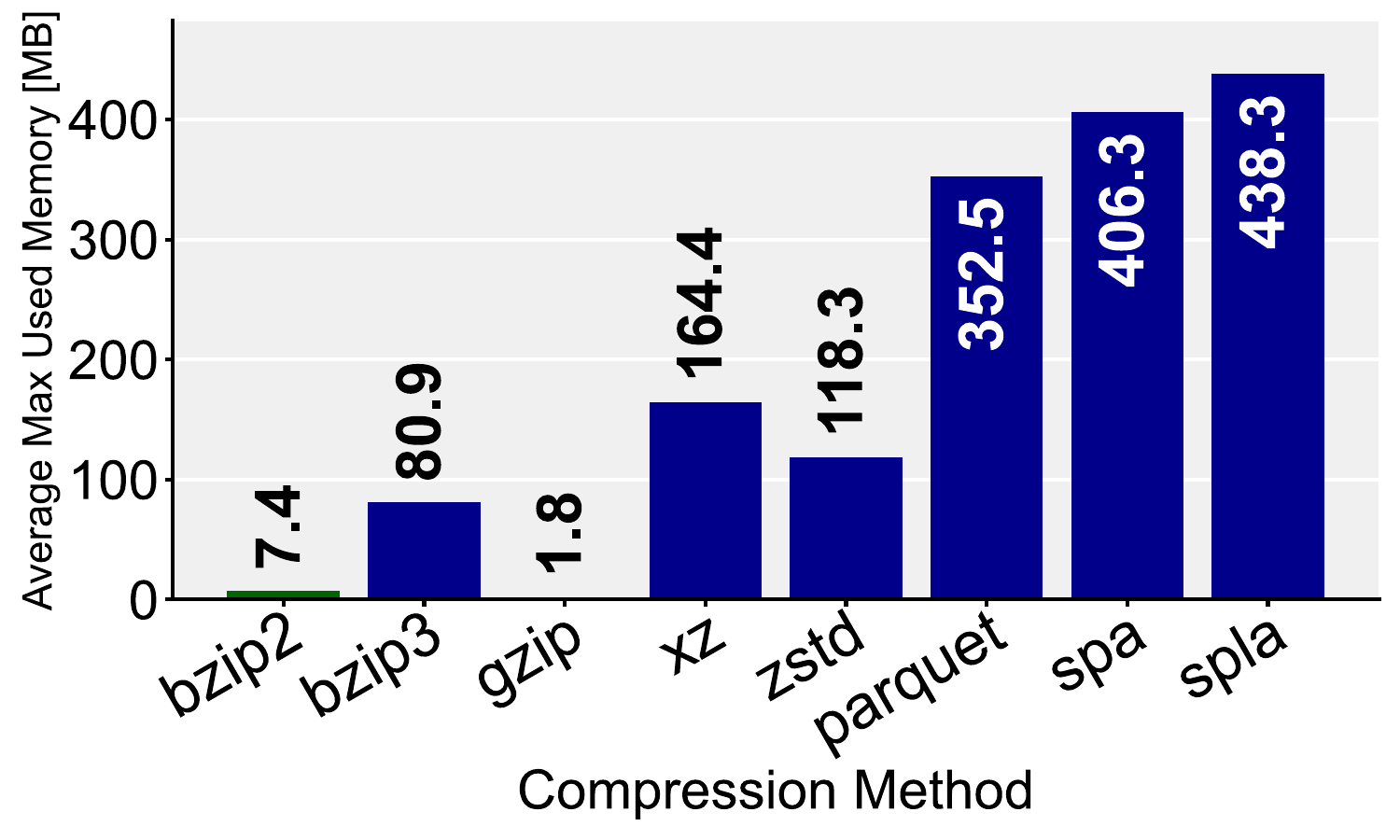}
  \end{subfigure}
  \hfill
  \begin{subfigure}{0.495\linewidth}
    \centering
    \textsf{\textmd{\tiny~~~~~~~~Decompression}} \\
    \includegraphics[width=\linewidth]{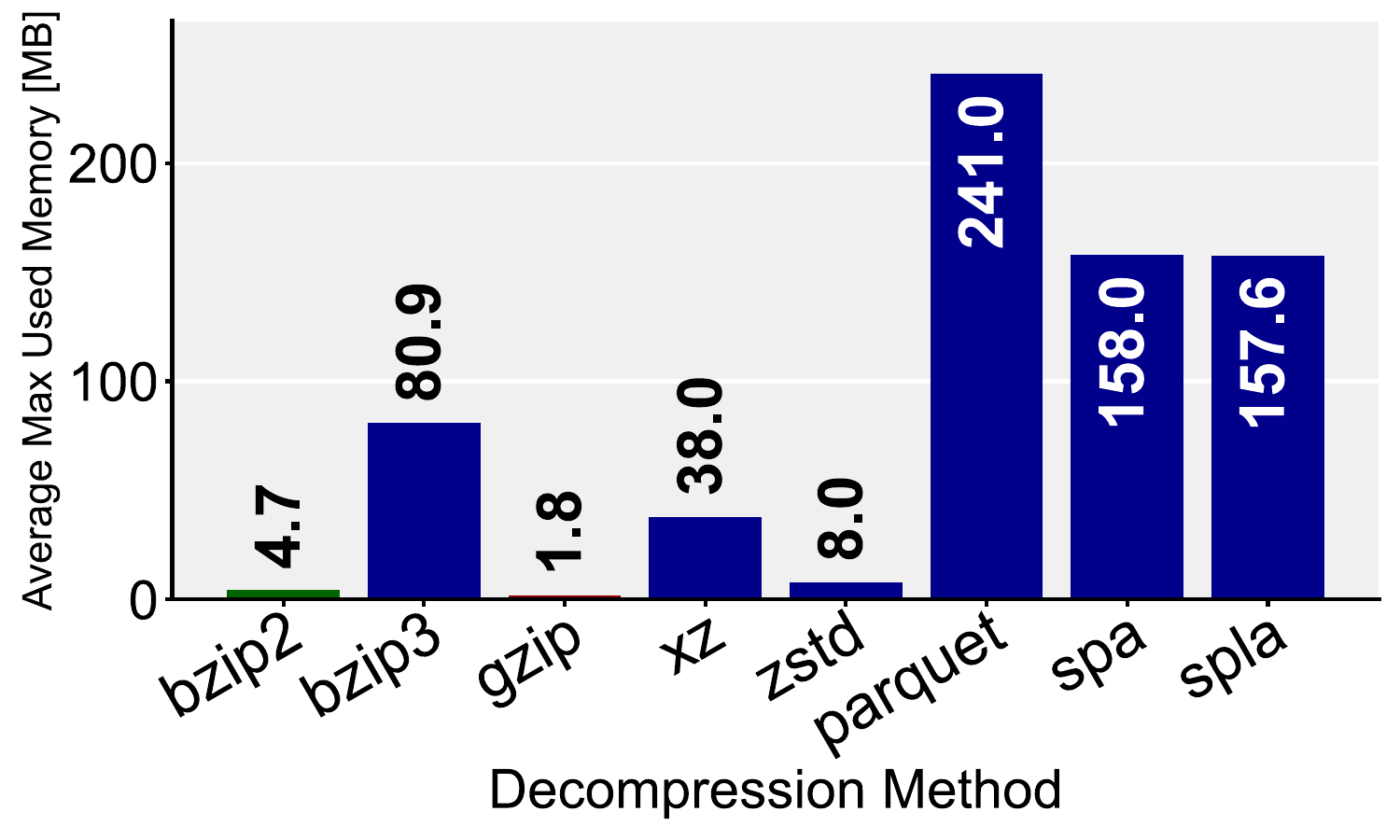}
  \end{subfigure}
  \caption{\textbf{Comparison of averaged maximum memory usage during compression/decompression of actual RWDs.}}
  \label{fig:real_max_memory}
\end{figure}

Maximum Memory consumption during compression and decompression of actual RWDs by our proposed method was relatively high, as shown in Fig.~\ref{fig:real_max_memory}. 
In LZ77-based compression methods, data exceeding the sliding window size is written to files sequentially, keeping memory usage relatively low. By contrast, SemantiPack requires all structural parts to be processed in memory, leading to higher memory usage. 
However, the memory requirements are not excessive and remain manageable on modern PCs and servers.

The results from EO1 to EO4 confirm that the proposed method, SemantiPack with RWD Profile, is effective for many data sets. In addition, while the improvement in compression ratio is about 20\% for lossless compression, it is believed that higher compression ratios can also be achieved if only lower numerical precision or numerical granularity needs to be retained with lossy compression. In particular, since there have been many studies on specific numerical sequence compression \cite{9551970,NASSRA2023100806,https://doi.org/10.1155/2012/539638,8130816,KETSHABETSWE2024e02008,9445966,4148768,7516069,6876024}, we believe that higher compression ratios can be achieved if these techniques are actively incorporated into SemantiPack.

\section{Conclusion}

Real-World Data (RWD) is now collected in huge volumes for tasks like marketing, traffic control, and energy planning. Storing and analyzing such large RWD is expensive, so many organizations either ignore the data or delete it. 

Our work tackles this gap by pairing an automatically generatable metadata schema (RWD Profile) with a structure-aware compression method (SemantiPack). The RWD Profile describes both structural and semantic characteristics of Real-World Data (RWD), and SemantiPack uses that profile to select and parallelize specialized encoders for every data field, achieving high compression while preserving the processing speed and source file reproducibility.

Comprehensive experiments on 27 CSV and JSON datasets demonstrated the effectiveness of the two pillars of the proposed method.
The automatic RWD Profile generator produced correct structural metadata for almost all of the datasets and, with the aid of modern LLMs, delivered semantic annotations whose accuracy exceeded 70\% for the most challenging attributes.
Guided by these profiles, SemantiPack achieved up to 23.2\% smaller archives for JSON and 19.3\% for CSV compared with the best general lossless compressors, while matching or surpassing them in processing speed thanks to parallelism.
Although SemantiPack generally outperforms conventional methods, it may be less effective for small datasets or those primarily composed of textual data.
These gains translate directly into lower storage costs and faster downstream data handling.

Because RWD Profile is format-agnostic and the compression pipeline is modular, the approach forms a general template for structured data management. Future work will therefore (i) extend profile vocabularies and compression layers to hierarchical formats such as YAML and XML, (ii) incorporate additional numeric and domain-specific encoders to push compression ratios and throughput even further, and (iii) exploit the rich metadata captured in RWD Profiles to automate data visualization, exploratory analysis, and ultimately data-driven decision support.

\appendices
\section{Detailed Metadata Specification of RWD Profile}\label{appendix-rwd}

Table~\ref{table:1} shows the metadata properties that appear in a class in the \texttt{dbp:RealWorldDataStructureGraph}'s \texttt{@graph} list.

\begin{table*}[htbp]
\centering
\caption{\textbf{List of metadata properties for a class in the \texttt{dbp:RealWorldDataStructureGraph}'s \texttt{@graph}.}}
\label{table:1}
\begin{tabular}{l|p{9.4cm}|l|l}
\hline
\textbf{Property Name (*: Required)} & \textbf{Description} & \textbf{Type} & \textbf{Category} \\ \hline\hline
\texttt{@id} * & A unique identifier for the data structure. \texttt{root} represents the root structure of the RWD (i.e., the overall structure of the dataset). & String & Structural \\ \hline
\texttt{@type} * & Represents the type of data structure: \newline 
- \texttt{"rdf:List"}: Indicates a list structure, such as JSON arrays (`[]`) or an entire CSV file. \newline 
- \texttt{"rdfs:Class"}: Represents class (object) structures, such as JSON objects (`{}`) or rows in a CSV file. \newline 
- \texttt{"dbp:RealWorldDataStructureProperty"}: Represents a property (data field), such as JSON keys or CSV columns. & String & Structural \\ \hline
\texttt{schema:rangeIncludes} & Indicates the \texttt{@id} of the value(s) that appear as children of the data structure. This includes data types defined in schema.org, \texttt{"rdfs:Class"} for elements in \texttt{"rdf:List"}, or \texttt{"dbp:RealWorldDataStructureProperty"} for elements in \texttt{"rdfs:Class"}. & Class / List & Structural \\ \hline
\texttt{schema:domainIncludes} & The inverse of \texttt{schema:rangeIncludes}, indicating the \texttt{@id} of the class (object) that may contain the specified class (object). & Class / List & Structural \\ \hline
\texttt{rdfs:label} * & The name of the structure, such as the key or column name in JSON or CSV. While \texttt{@id} is unique, \texttt{rdfs:label} may not be unique if JSON or CSV contains duplicate keys or column names. & String & Structural \\ \hline
\texttt{rdfs:comment} & A description of the data field. & String & Semantic \\ \hline
\texttt{dbp:itemType} & The semantic type of the data field. For instance, even if the value type is a string, it may semantically represent a datetime. & String & Semantic \\ \hline
\texttt{schema:unitText} & The unit of numerical data fields. Appropriate units should be selected from the UN/CEFACT Common Codes for Units of Measure Used in International Trade \cite{un-cefact-common-code}. & String & Semantic \\ \hline
{\tabcolsep = 0pt \begin{tabular}{l}\texttt{dbp:VariableCharac-}\\\texttt{teristicEnumeration}\end{tabular}} & {\tabcolsep = 0pt \begin{tabular}{l}The qualitative characteristic of variables (e.g., Nominal, Ordinal, Interval, Propor-\\tional).\end{tabular}} & String & Semantic \\ \hline
\texttt{dbp:dbpaDateTimeFormat} & The format of datetime properties, compatible with Python or Rust parsers. & String & Semantic \\ \hline
\texttt{dbp:dbpaCompress} & Indicates whether the proposed compression layer is enabled for a list. & Boolean & Structural \\ \hline
\texttt{dbp:dbpaCompressListID} & A unique ID for lists to be compressed using the proposed method. & Integer & Structural \\ \hline
\texttt{dbp:dbpaCompressRowID} & Represents the structure ID of a row in the list to be compressed, corresponding to a shared \texttt{dbp:dbpaCompressListID}. & Integer & Structural \\ \hline
{\tabcolsep = 0pt \begin{tabular}{l}\texttt{dbp:dbpaCompress}\\\texttt{ParentListID}\end{tabular}} & Indicates the ID of the list to which this data structure belongs for compression. & Integer & Structural \\ \hline
\texttt{dbp:dbpaCompressColumnID} & A unique ID assigned to data fields in the list being compressed. & Integer & Structural \\ \hline
\texttt{dbp:dbpaChildrenLists} & The ID of sublists contained in the data field. & List & Structural \\ \hline
\texttt{dbp:RangeMin} & The minimum value (inclusive) for numerical data fields. & String & Structural \\ \hline
\texttt{dbp:RangeMax} & The maximum value (exclusive) for numerical data fields. & String & Structural \\ \hline
\texttt{dbp:PrecisionBytes} & The number of bytes required to ensure precision for numerical data fields. & Integer & Structural \\ \hline
\texttt{dbp:isMostlyConstant} & Indicates whether the values in the data field remain mostly constant. & Boolean & Structural \\ \hline
\texttt{dbp:isEnumValue} & Indicates whether the values in the data field are limited to 256 unique patterns. & Boolean & Structural \\ \hline
\texttt{dbp:DecimalPlaces} & The number of decimal places to retain for precision in numerical data fields. & Integer & Structural \\ \hline
\texttt{dbp:BaseIncrement} & The most frequent difference value for numerical data fields. & String & Structural \\ \hline
\texttt{dbp:UseBaseIncrement} & Indicates whether more than 75\% of values in a numerical data field form a sequence with a consistent difference. & Boolean & Structural \\ \hline
\end{tabular}
\end{table*}

\section{Examples of JSON-LD Representation of RWD Profile}\label{appendix-rwd-example}

\subsection{RWD Profile for the CSV File}\label{appendix-rwd-example-1}

The following JSON-LD sample is a JSON-LD representation of RWD Profile corresponding to the CSV file example described in Section~\ref{sec:example-rwd}:

\begin{tiny}\begin{verbatim}
{
  "@id": "https://path.to/this.jsonld",
  "@type": "dbp:RealWorldDataFieldProfile",
  "@context": {
    "dbp": "https://exdata.co.jp/dbp/schema/",
    "rdf": "https://www.w3.org/1999/02/22-rdf-syntax-ns#",
    "rdfs": "http://www.w3.org/2000/01/rdf-schema#",
    "schema": "https://schema.org/"
  },
  "schema:name": "Sample RWD Profile for CSV",
  "dbp:structure": {
    "@type": "dbp:RealWorldDataStructureGraph",
    "@graph": [
      {
        "@id": "root",
        "@type": "rdf:List",
        "rdfs:label": "root",
        "schema:rangeIncludes": { "@id": "class1" },
        "dbp:dbpaCompress": true,
        "dbp:dbpaCompressListID": 0
      },
      {
        "@id": "class1",
        "@type": "rdfs:Class",
        "rdfs:label": "class1",
        "schema:rangeIncludes": [
          { "@id": "datetime" }, { "@id": "id" }, { "@id": "seq" },
          { "@id": "latitude" }, { "@id": "longitude" }
        ],
        "schema:domainIncludes": { "@id": "root" },
        "dbp:dbpaCompressRowID": 0
      },
      {
        "@id": "datetime",
        "@type": "dbp:RealWorldDataStructureProperty",
        "rdfs:label": "datetime",
        "dbp:itemType": "DateTime",
        "rdfs:comment": "Timestamp when an item was recorded.",
        "schema:rangeIncludes": { "@id": "schema:Date" },
        "schema:domainIncludes": { "@id": "class1" },
        "dbp:VariableCharacteristicEnumeration": "Interval",
        "dbp:dbpaDateTimeFormat": "%Y-%m-%dT%H:%M:%S",
        "dbp:dbpaCompressParentListID": 0,
        "dbp:dbpaCompressColumnID": 0
      },
      {
        "@id": "id",
        "@type": "dbp:RealWorldDataStructureProperty",
        "rdfs:label": "id",
        "dbp:itemType": "String(32)",
        "rdfs:comment": "Unique identifier for each item.",
        "schema:rangeIncludes": { "@id": "schema:Text" },
        "schema:domainIncludes": { "@id": "class1" },
        "dbp:VariableCharacteristicEnumeration": "Nominal",
        "dbp:isEnumValue": false,
        "dbp:dbpaCompressParentListID": 0,
        "dbp:dbpaCompressColumnID": 1
      },
      {
        "@id": "seq",
        "@type": "dbp:RealWorldDataStructureProperty",
        "rdfs:label": "seq",
        "dbp:itemType": "Integer",
        "rdfs:comment": "Sequential Number of data record.",
        "schema:rangeIncludes": { "@id": "schema:Integer" },
        "schema:domainIncludes": { "@id": "class1" },
        "dbp:VariableCharacteristicEnumeration": "Ordinal",
        "dbp:dbpaCompressParentListID": 0,
        "dbp:dbpaCompressColumnID": 2,
        "dbp:RangeMin": "100",
        "dbp:RangeMax": "999999",
        "dbp:BaseIncrement": 1,
        "dbp:UseBaseIncrement": true
      },
      {
        "@id": "latitude",
        "@type": "dbp:RealWorldDataStructureProperty",
        "rdfs:label": "latitude",
        "dbp:itemType": "Float",
        "rdfs:comment": "Geographic coordinate representing north-south position",
        "schema:unitText": "DD",
        "schema:rangeIncludes": { "@id": "schema:Float" },
        "schema:domainIncludes": { "@id": "class1" },
        "dbp:VariableCharacteristicEnumeration": "Proportional",
        "dbp:dbpaCompressParentListID": 0,
        "dbp:dbpaCompressColumnID": 3,
        "dbp:RangeMin": "35.15300000",
        "dbp:RangeMax": "35.15999999",
        "dbp:DecimalPlaces:": 6,
        "dbp:PrecisionBytes": 2
      },
      {
        "@id": "longitude",
        "@type": "dbp:RealWorldDataStructureProperty",
        "rdfs:label": "longitude",
        "dbp:itemType": "Float",
        "rdfs:comment": "Geographic coordinate representing east-west position",
        "schema:unitText": "DD",
        "schema:rangeIncludes": { "@id": "schema:Float" },
        "schema:domainIncludes": { "@id": "class1" },
        "dbp:VariableCharacteristicEnumeration": "Interval",
        "dbp:dbpaCompressParentListID": 0,
        "dbp:dbpaCompressColumnID": 4,
        "dbp:RangeMin": "136.9700000",
        "dbp:RangeMax": "136.9899999",
        "dbp:DecimalPlaces:": 5,
        "dbp:PrecisionBytes": 2
      }
    ]
  },
  "schema:dateCreated": "2024-12-31T23:59:59.999999+09:00",
  "schema:encodingFormat": "text/csv",
  "dbp:csvHasHeader": false,
  "dbp:csvSeparator": ",",
  "dbp:newLineCharacter": "LF"
}
\end{verbatim}\end{tiny}

The structure node with \texttt{@id: root} in the \texttt{@graph} property's list has \texttt{@type: rdf:List}, indicating that the CSV file comprises multiple rows in a list structure. The structure node of each row in the \texttt{@id: root}'s list is specified in \texttt{schema:rangeIncludes}, which points to a structure node with \texttt{@id: class1}. The structure node with \texttt{@id: class1} contains properties (\texttt{datetime}, \texttt{id}, \texttt{seq}, \texttt{latitude}, \texttt{longitude}) specified in \texttt{schema:rangeIncludes}, each of which has its data type indicated by \texttt{dbp:itemType}.

Metadata for compressing RWD, such as compression target lists, data arrangements in each property, precision, and the like, is specified in each structure node in \texttt{@graph} list. For example, in the structure node with \texttt{@id: datetime}, the scale of variables and the date/time format used during compression are specified by the properties \texttt{dbp:VariableCharacteristicEnumeration} and \texttt{dbp:dbpaDateTimeFormat}, respectively.
Additionally, the structural node representing the list to be compressed (\texttt{@id: root}) is assigned the property \texttt{dbp:dbpaCompressListID}. Each structural node corresponding to a row in this list (\texttt{@id: class1}) is assigned the same value for \texttt{dbp:dbpaCompressRowID} as \texttt{dbp:dbpaCompressListID}. Similarly, each structural node representing a column in the list (\texttt{datetime}, \texttt{id}, \texttt{seq}, \texttt{latitude}, \texttt{longitude}) is assigned the same value for \texttt{dbp:dbpaCompressParentListID} as \texttt{dbp:dbpaCompressListID}, along with a unique column ID within the list, \texttt{dbp:dbpaCompressColumnID}.

\subsection{RWD Profile for the JSON File}\label{appendix-rwd-example-2}

The following JSON-LD sample is a JSON-LD representation of RWD Profile corresponding to the JSON file example described in Section~\ref{sec:example-rwd}:

\begin{tiny}\begin{verbatim}
{
  "@id": "https://path.to/this.jsonld",
  "@type": "dbp:RealWorldDataFieldProfile",
  "@context": {
    "dbp": "https://exdata.co.jp/dbp/schema/",
    "rdf": "https://www.w3.org/1999/02/22-rdf-syntax-ns#",
    "rdfs": "http://www.w3.org/2000/01/rdf-schema#",
    "schema": "https://schema.org/"
  },
  "schema:name": "Sample RWD Profile for JSON",
  "dbp:structure": {
    "@type": "dbp:RealWorldDataStructureGraph",
    "@graph": [
      {
        "@id": "root",
        "@type": "rdf:List",
        "rdfs:label": "root",
        "schema:rangeIncludes": { "@id": "class1" },
        "dbp:dbpaCompress": true,
        "dbp:dbpaCompressListID": 0
      },
      {
        "@id": "class1",
        "@type": "rdfs:Class",
        "rdfs:label": "class1",
        "schema:rangeIncludes": [
          { "@id": "dateStart" }, { "@id": "dateEnd" }, { "@id": "id" },
          { "@id": "deviceType" }, { "@id": "points" }
        ],
        "schema:domainIncludes": { "@id": "root" },
        "dbp:dbpaCompressRowID": 0
      },
      {
        "@id": "dateStart",
        "@type": "dbp:RealWorldDataStructureProperty",
        "rdfs:label": "dateStart",
        "dbp:itemType": "DateTime",
        "rdfs:comment": "Timestamp when an item was started to record.",
        "schema:rangeIncludes": { "@id": "schema:Date" },
        "schema:domainIncludes": { "@id": "class1" },
        "dbp:VariableCharacteristicEnumeration": "Interval",
        "dbp:dbpaDateTimeFormat": "%Y-%m-%dT%H:%M:%S",
        "dbp:dbpaCompressParentListID": 0,
        "dbp:dbpaCompressColumnID": 0
      },
      {
        "@id": "dateEnd",
        "@type": "dbp:RealWorldDataStructureProperty",
        "rdfs:label": "dateEnd",
        "dbp:itemType": "DateTime",
        "rdfs:comment": "Timestamp when an item was ended to record.",
        "schema:rangeIncludes": { "@id": "schema:Date" },
        "schema:domainIncludes": { "@id": "class1" },
        "dbp:VariableCharacteristicEnumeration": "Interval",
        "dbp:dbpaDateTimeFormat": "%Y-%m-%dT%H:%M:%S",
        "dbp:dbpaCompressParentListID": 0,
        "dbp:dbpaCompressColumnID": 1
      },
      {
        "@id": "id",
        "@type": "dbp:RealWorldDataStructureProperty",
        "rdfs:label": "id",
        "dbp:itemType": "String(32)",
        "rdfs:comment": "Unique identifier for each item.",
        "schema:rangeIncludes": { "@id": "schema:Text" },
        "schema:domainIncludes": { "@id": "class1" },
        "dbp:VariableCharacteristicEnumeration": "Nominal",
        "dbp:isEnumValue": false,
        "dbp:dbpaCompressParentListID": 0,
        "dbp:dbpaCompressColumnID": 2
      },
      {
        "@id": "deviceType",
        "@type": "dbp:RealWorldDataStructureProperty",
        "rdfs:label": "deviceType",
        "dbp:itemType": "String(3)",
        "rdfs:comment": "Type of the device.",
        "schema:rangeIncludes": { "@id": "schema:Text" },
        "schema:domainIncludes": { "@id": "class1" },
        "dbp:VariableCharacteristicEnumeration": "Nominal",
        "dbp:isEnumValue": true,
        "dbp:dbpaCompressParentListID": 0,
        "dbp:dbpaCompressColumnID": 3
      },
      {
        "@id": "points",
        "@type": "dbp:RealWorldDataStructureProperty",
        "rdfs:label": "points",
        "dbp:itemType": "list",
        "rdfs:comment": "Location history of a record.",
        "schema:rangeIncludes": { "@id": "list2" },
        "schema:domainIncludes": { "@id": "class1" },
        "dbp:dbpaCompressParentListID": 0,
        "dbp:dbpaCompressColumnID": 4,
        "dbp:dbpaChildrenLists": [1]
      },
      {
        "@id": "list2",
        "@type": "rdf:List",
        "rdfs:label": "list2",
        "schema:domainIncludes": { "@id": "points" },
        "schema:rangeIncludes": { "@id": "class2" },
        "dbp:dbpaCompress": true,
        "dbp:dbpaCompressListID": 1
      },
      {
        "@id": "class2",
        "@type": "rdfs:Class",
        "rdfs:label": "class2",
        "schema:rangeIncludes": [{ "@id": "latitude" }, { "@id": "longitude" }],
        "schema:domainIncludes": { "@id": "list2" },
        "dbp:dbpaCompressRowID": 1
      },
      {
        "@id": "latitude",
        "@type": "dbp:RealWorldDataStructureProperty",
        "rdfs:label": "latitude",
        "dbp:itemType": "Float",
        "rdfs:comment": "Geographic coordinate representing north-south position",
        "schema:unitText": "DD",
        "schema:rangeIncludes": { "@id": "schema:Float" },
        "schema:domainIncludes": { "@id": "class2" },
        "dbp:VariableCharacteristicEnumeration": "Proportional",
        "dbp:dbpaCompressParentListID": 1,
        "dbp:dbpaCompressColumnID": 0,
        "dbp:RangeMin": "35.153000000",
        "dbp:RangeMax": "35.159999999",
        "dbp:DecimalPlaces:": 6,
        "dbp:PrecisionBytes": 2
      },
      {
        "@id": "longitude",
        "@type": "dbp:RealWorldDataStructureProperty",
        "rdfs:label": "longitude",
        "dbp:itemType": "Float",
        "rdfs:comment": "Geographic coordinate representing east-west position",
        "schema:unitText": "DD",
        "schema:rangeIncludes": { "@id": "schema:Float" },
        "schema:domainIncludes": { "@id": "class2" },
        "dbp:VariableCharacteristicEnumeration": "Interval",
        "dbp:dbpaCompressParentListID": 1,
        "dbp:dbpaCompressColumnID": 1,
        "dbp:RangeMin": "136.97000000",
        "dbp:RangeMax": "136.98999999",
        "dbp:DecimalPlaces:": 7,
        "dbp:PrecisionBytes": 2
      }
    ]
  },
  "schema:dateCreated": "2024-12-31T23:59:59.999999+09:00",
  "schema:encodingFormat": "application/json"
}
\end{verbatim}\end{tiny}

Similar to the CSV example, the structure with \texttt{@id: root} is of type \texttt{rdf:List}, and its \texttt{schema:rangeInc ludes} specifies the structure of each object in the list, which corresponds to \texttt{@id: class1}. The properties (\texttt{dateStart}, \texttt{dateEnd}, \texttt{id}, \texttt{positions}) within \texttt{@id: class1} are specified in \texttt{schema:rangeIncludes}, with metadata about their data types and semantics included. The \texttt{positions} field contains a nested list structure, which is further detailed in RWD Profile.

\section{Example of prompt for Semantic Profile generation}\label{appendix-prompt-examples}

We used the prompt below to get each data field’s primary Semantic Profile.

\begin{tiny}\begin{verbatim}
You are a data analysis specialist.
No matter what unknown data you are given, you know what that data represents.
However, the output does not have to include the actual data.
Please analyze the data I am about to give you.
Label Name of Data: {path to the data field}
Sample Values of Data: {some data samples from the data field}
\end{verbatim}\end{tiny}

We also supplied a MetaDataModel schema that defines the expected JSON structure; this class is employed via each provider’s Structured Output feature to constrain the LLM’s output to a consistent format.

\begin{tiny}\begin{verbatim}
class MetaDataModel(BaseModel):
  data_name: str = Field(..., title="appropriate name of the data in English.")
  data_type: Literal["Integer", "Float", "Boolean", "String", "Null", "Date",
    "Time", "DateTime"] = Field(..., title="type of data field")
  variable_characteristic: Literal["Nominal", "Ordinal", "Interval", "Propor
    tional"] = Field(..., title="characteristic of variable")
  unit: str = Field(..., title="Select one from UN/CEFACT Common Codes for
    Units of Measurement; output only common code.")
  description: str = Field(..., title="Short description of data content and
    meaning.")
  schema_url: str = Field(..., title="Select one vocabulary that is close to
    the schema.org vocabulary; output the schema.org vocabulary URL.")
\end{verbatim}\end{tiny}

When the response to the initial prompt identified a field’s \texttt{data\_type} as \texttt{Date}, \texttt{Time}, or \texttt{DateTime}, we issued an additional prompt below requesting the single Rust chrono-compliant format string for that datetime field.

\begin{tiny}\begin{verbatim}
You are the expert of the date and time format.
Please tell me the format of the following date and time data according to
Rust's chrono::format.
You only need to provide the \"one format\" of the data.
Please pay attention to data padding. When padding is present except for years,
a \"-\" is included after the \"%\".
Please also infer the format of the time zone according to Rust's chrono::format.
\end{verbatim}\end{tiny}

We applied the DateTimeModel schema to enforce the structure of the response returned by the datetime format prompt.

\begin{tiny}\begin{verbatim}
class DateTimeModel(BaseModel):
  dt_format: str = Field(..., title="Date and time format.",
  example="%Y-%m-%d %H:%M:%S")
\end{verbatim}\end{tiny}

\bibliographystyle{unsrt}
\bibliography{references}

\begin{IEEEbiography}[{\includegraphics[width=1in,height=1.25in,clip,keepaspectratio]{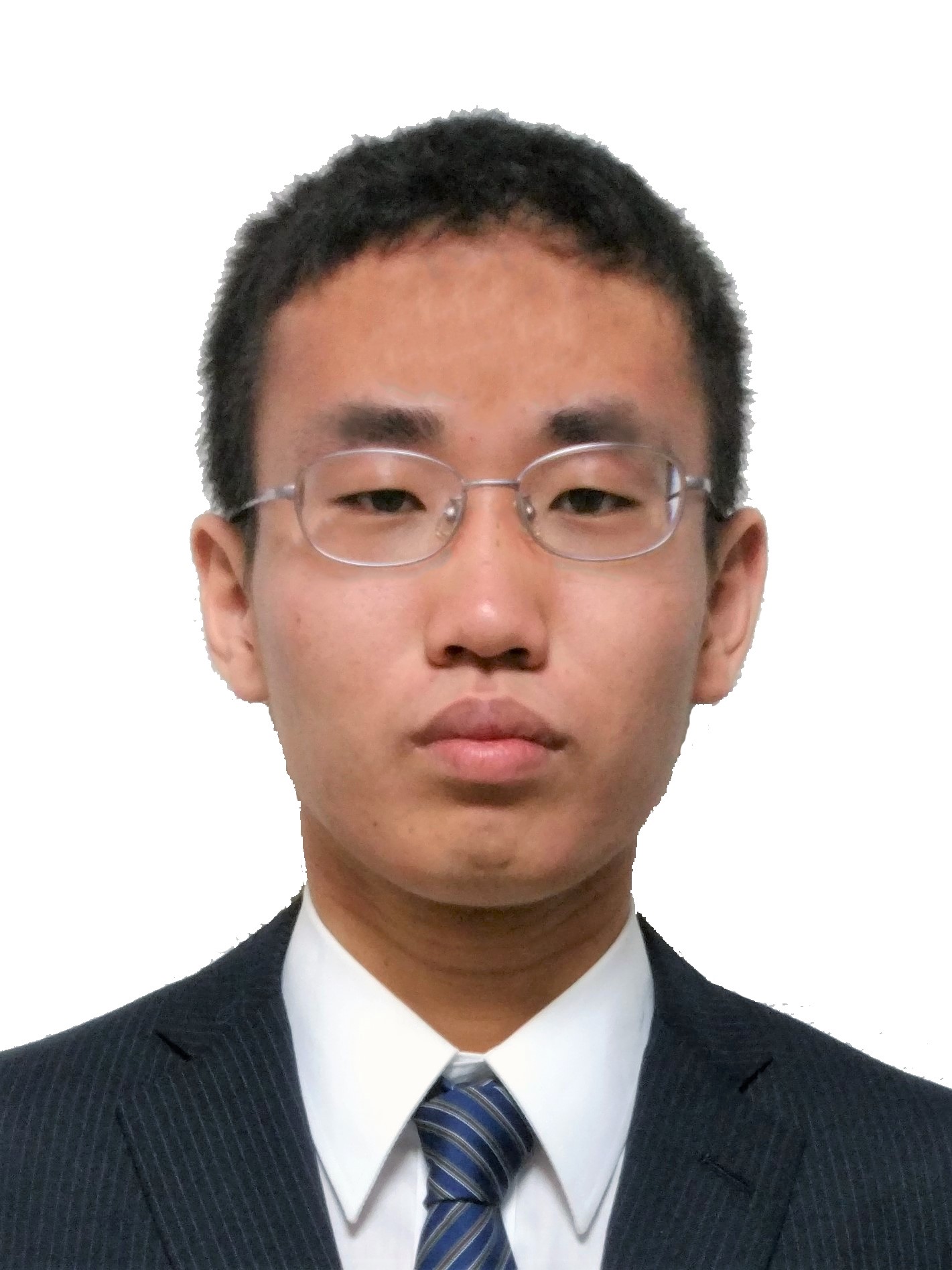}}]{Yoshiteru Nagata} received his B.E. and M.E. degrees in Engineering from Nagoya University, Japan in 2021, and 2023 respectively. From 2023, he has been a doctoral student in the Graduate School of Engineering, Nagoya University. He has been also Rinnai Scholarship Foundation Scholarship Student from 2021. His research interests include ubiquitous computing, person-flow estimation, autonomous driving, and real-world data management.
\end{IEEEbiography}

\begin{IEEEbiography}[{\includegraphics[width=1in,height=1.25in,clip,keepaspectratio]{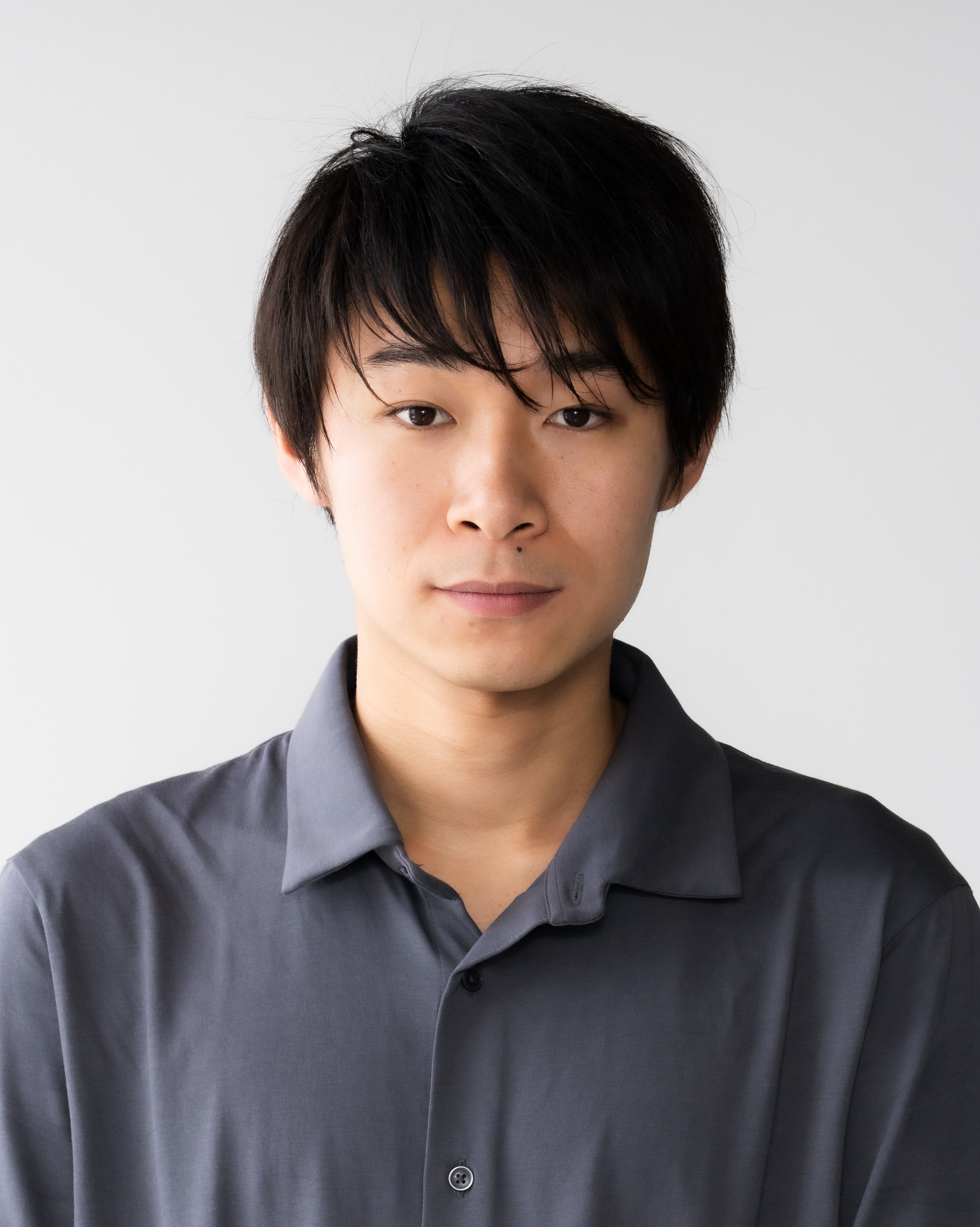}}]{Daiki Kohama} received his B.E. and M.E. degrees in Engineering from Nagoya University, Japan, in 2023 and 2025. From 2025, he has been a doctoral student in the Graduate School of Engineering, Nagoya University. His research interests include ubiquitous computing, computer vision, and 3D reconstruction.
\end{IEEEbiography}

\begin{IEEEbiography}[{\includegraphics[width=1in,height=1.25in,clip,keepaspectratio]{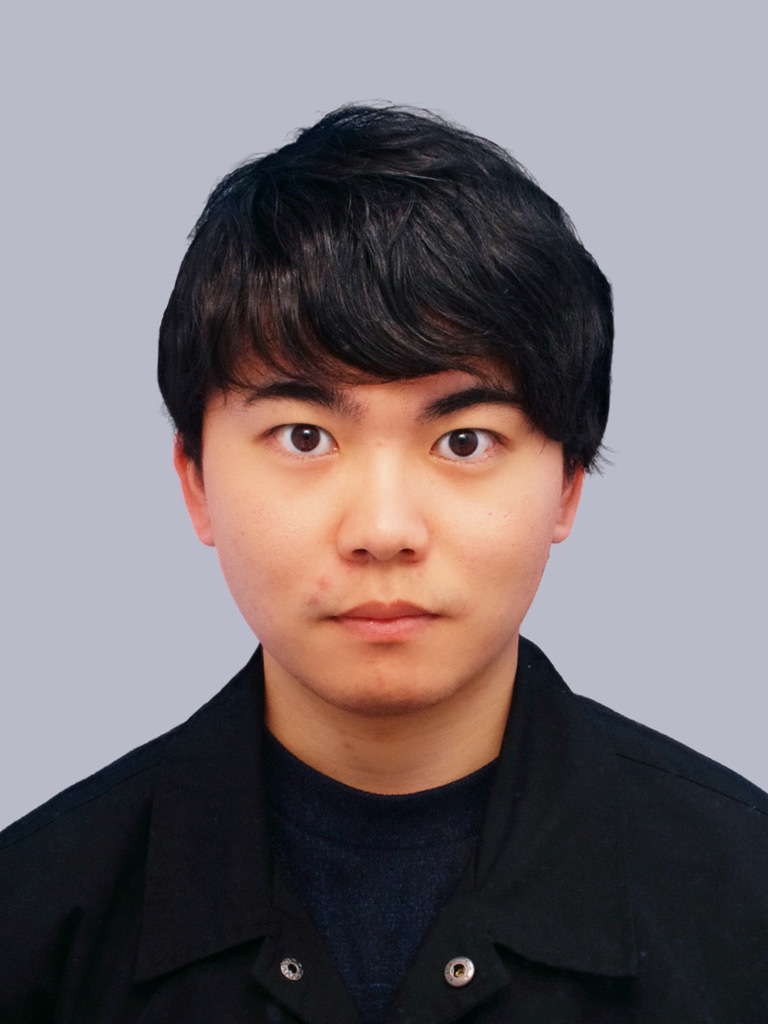}}]{Yoshiki Watanabe} received his B.E. and M.E. degrees in Engineering from Nagoya University, Japan, in 2023 and 2025. From 2025, he has been a doctoral student in the Graduate School of Engineering, Nagoya University. His research interests include Human-Computer Interaction (HCI) and Virtual Reality (VR).
\end{IEEEbiography}

\begin{IEEEbiography}[{\includegraphics[width=1in,height=1.25in,clip,keepaspectratio]{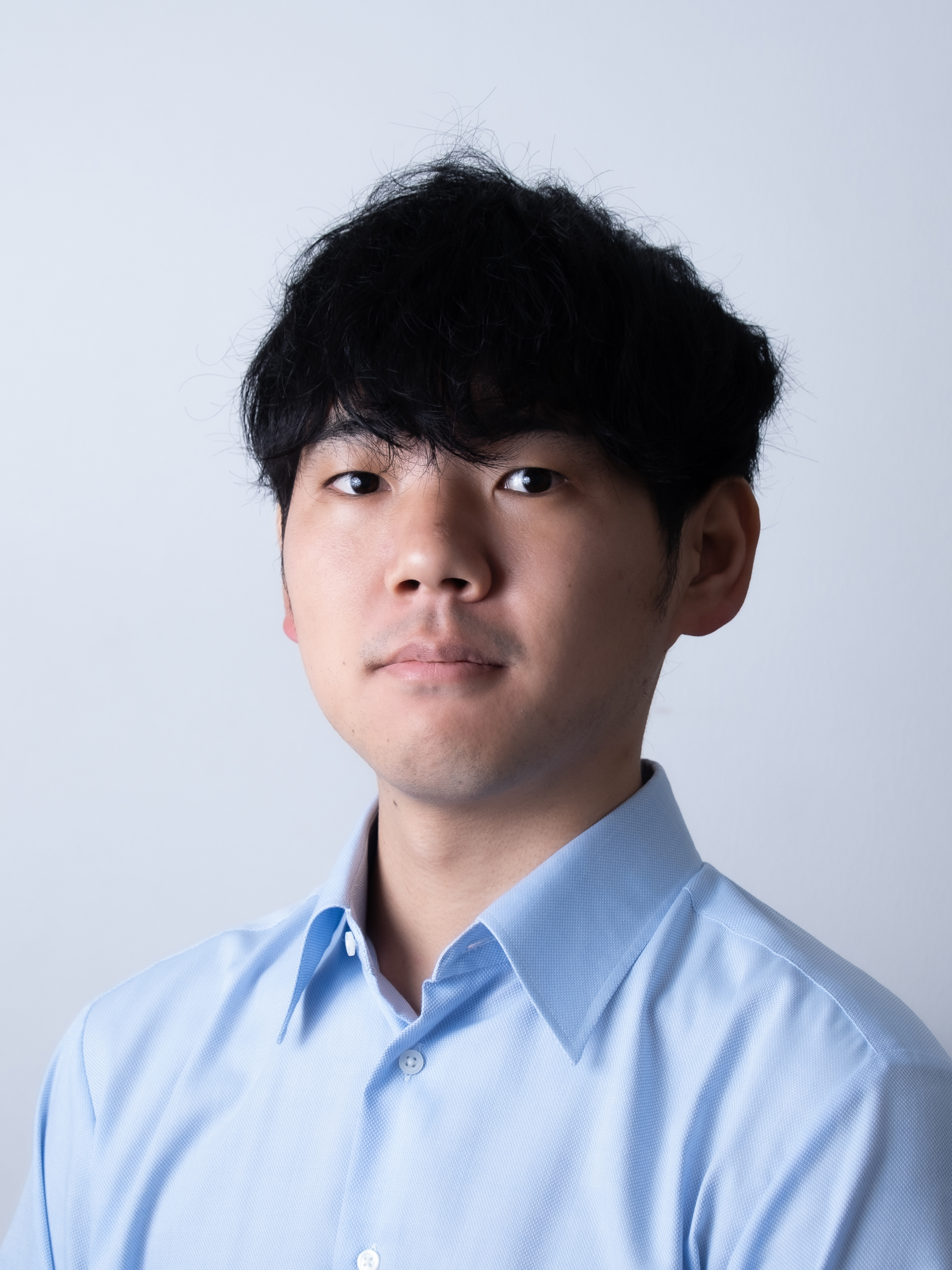}}]{Shin Katayama} is a project assistant professor in Graduate School of Engineering, Nagoya University, Japan. He received Ph.D. degree in engineering from Nagoya University, Japan in 2023.
His current research interests include human-computer interaction, ubiquitous computing systems, and affective computing.
\end{IEEEbiography}

\begin{IEEEbiography}[{\includegraphics[width=1in,height=1.25in,clip,keepaspectratio]{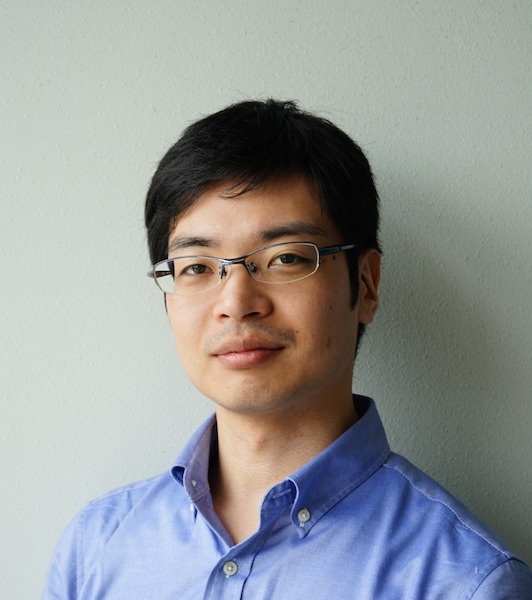}}]{Kenta Urano} received his B.E., M.E. and Ph.D. degrees in Engineering from Nagoya University, Japan in 2016, 2018, and 2021, respectively. From 2021, he is an assistant professor in Graduate School of Engineering, Nagoya University. His research interests include location based system, human activity recognition, real-world data modeling, and biosignal entertainment computing.
\end{IEEEbiography}

\begin{IEEEbiography}[{\includegraphics[width=1in,height=1.25in,clip,keepaspectratio]{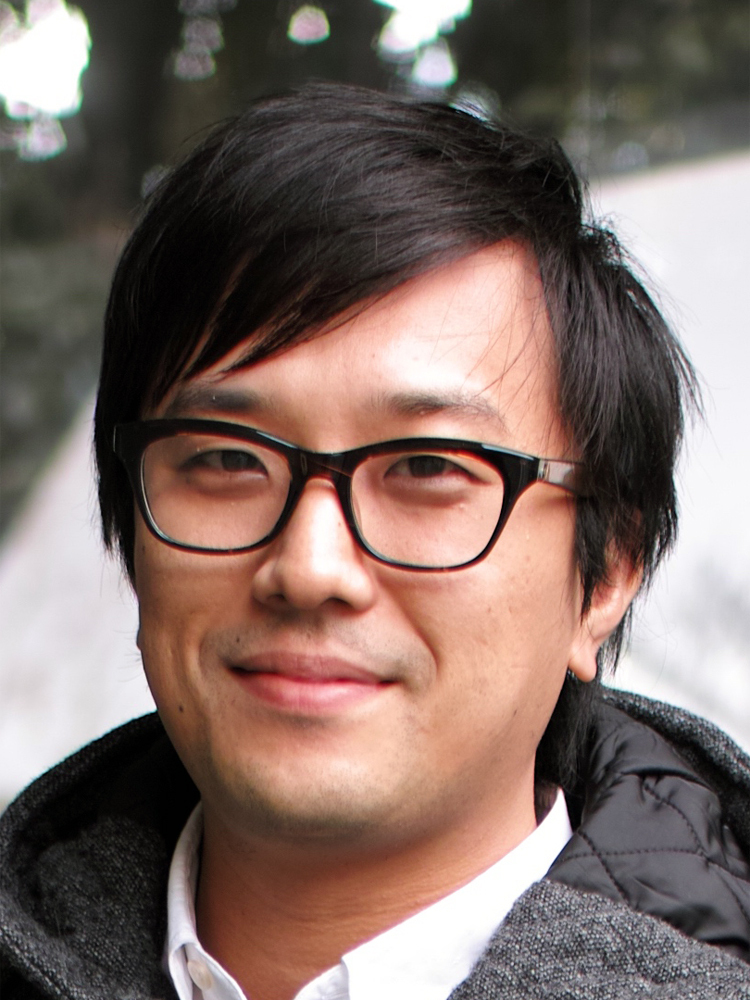}}]{Takuro Yonezawa} is an associate professor in Graduate School of Engineering, Nagoya University, Japan. He received Ph.D. degree in the Media and Governance from Keio University in 2010. His research interests are the intersection of the distributed systems, human-computer interaction and sensors/actuators technologies. He is a member of IPSJ, IEICE and ACM.
\end{IEEEbiography}

\begin{IEEEbiography}[{\includegraphics[width=1in,height=1.25in,clip,keepaspectratio]{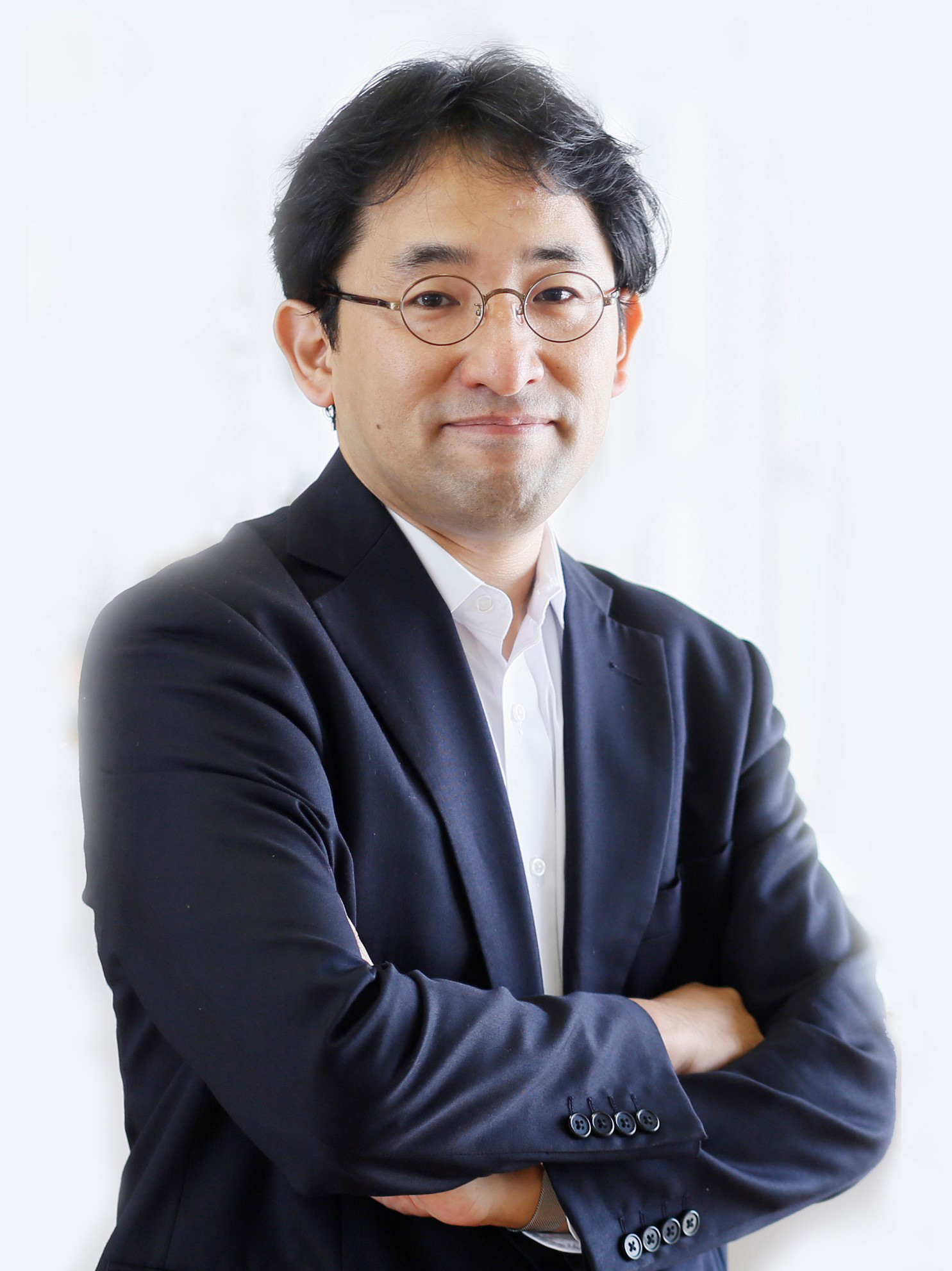}}]{Nobuo Kawaguchi} received his B.E., M.E. and Ph.D. degrees in computer science from Nagoya University, Japan, in 1990, 1992, and 1995, respectively. From 1995 he was an associate professor in the department of Electrical and Electronic Engineering and Information Engineering, School of Engineering, Nagoya University. Since 2009, he has been a professor in the Graduate School of Engineering, Nagoya University. His research interests are in the areas of human activity recognition, smart environmental system and ubiquitous communication system.
\end{IEEEbiography}

\EOD

\end{document}